\documentclass{ws-ijbc}
\usepackage{mathtools}
\usepackage{xcolor}
\usepackage[hypertexnames=false]{hyperref}
\hypersetup{colorlinks=false,allbordercolors=blue,pdfborderstyle={/S/U/W 1}}

\bibpunct{[}{]}{,}{a}{}{;}

\makeatletter
\def\toclevel@appendix{0}
\makeatother

\renewcommand{\theappendixc}{\Alph{appendixc}}
\begin{document}
\catchline{}{}{}{}{}
\markboth{S. Roy, A. Ray $\&$ A. R. Chowdhury}{KCC Geometry of the Forced Duffing Oscillator}
\title{Geometric Structure of the Strange Attractor in the Forced Duffing Oscillator: A KCC Theory Approach}
\author{Somnath Roy\footnote{Corresponding author.}}
\address{Department of Basic Science and Humanities,\\
Institute of Engineering $\&$ Management,\\
University of Engineering and Management, Kolkata, West Bengal, India}
\author{Anirban Ray}
\address{Department of Physics, Gour Mahavidyalaya,\\
Malda, West Bengal, India}
\author{Asesh Roy Chowdhury}
\address{Department of Physics, Jadavpur University,\\
Kolkata, West Bengal, India}
\maketitle

\begin{abstract}
The maximal Lyapunov exponent is a widely used metric of chaos, but its asymptotic value fails to provide us much about the development of the instability locally along a trajectory. Here, we study this geometric feature of the periodically forced double well Duffing oscillator using the Kosambi-Cartan-Chern (KCC) theory based on Finsler geometry. We transform the nonautonomous oscillator into an autonomous system in three dimensions and calculate the corresponding KCC geometric quantities and the evolution of the deviation vector of the trajectories. We show how the local Jacobi instability encountered along the motion is connected to the stretching that generates the \textit{strange attractor}. A numerical comparison indicates that the longtime stability behavior of the KCC instability exponent and the maximal Lyapunov exponent is identical, whereas the KCC description retains information on the transient geometric instability along the trajectory. The results give a geometric interpretation of the chaotic divergence of the forced Duffing oscillator and shed light on its relation to the usual Lyapunov stability.
\end{abstract}



\section{Introduction}
The study of the transition from deterministic predictability to chaos is one of the most explored phenomena in nonlinear dynamical systems. Now a dynamical system evolving over time towards a specific regime (or states) in phase space, when dissipation is associated, is called \textit{attractor}, regardless of its starting point within a certain region. Periodic and quasi-periodic systems often tend to approach a fixed point or  limit cycle or tori type attractor, whereas chaotic systems tend to generate a chaotic attractor. In this article, we discuss a special case of a chaotic attractor widely known as \textit{a strange attractor} \citep{ott1981strange,ruelle1989chaotic}. Due to continuous stretching and folding of the phase space, the strange attractor shows a complex topology with a non-integer fractal dimension. A large body of literature is devoted to the development of the topology of the strange attractor \citep{gilmore1998topological,tsankov2003strange,tsankov2004topological}. Canonical examples of models such as the Ueda oscillator \citep{ueda1991survey}, Lorenz attractor \citep{sparrow2012lorenz}, and Rossler attractor \citep{letellier2006rossler} have been used for decades for the basic understanding of complex phenomena such as symmetry breaking, period-doubling cascades, and crisis bifurcation \citep{pikovsky1991symmetry,heagy1994birth}. The study of these phenomena has mainly been based on the numerical evaluation of Poincaré sections, bifurcation diagrams, and, most importantly, the maximum Lyapunov exponent (MLE), which measures the rate of exponential divergence of nearby trajectories that gives rise to chaotic regimes. In fundamental physics and applied engineering, the emergence of strange attractors often requires critical understanding. In some mechanical structures and coupled power grid networks, abrupt high-amplitude stresses can result from chaotic oscillations, which are undesirable and can lead to catastrophic material fatigue \citep{foong2003chaos} and system synchronization failure \citep{halekotte2021transient,yu2003power}. Alternatively, chaotic dynamics have been utilized in various areas of engineering applications, such as energy harvesting \citep{kumar2019energy}, vibration control \citep{liu2023chaotic}, chaotic synchronization \citep{boccaletti2002synchronization}, image processing \citep{wang2010chaotic}, and cryptography \citep{amigo2007theory}.

The double-well forced Duffing oscillator serves as one of the archetypal non-autonomous models, which displays a chaotic strange attractor under certain values of the parameters \citep{holmes1979nonlinear,wiggins1987chaos}. The unforced system is bistable and has two potential minima and maxima due to its negative stiffness and positive cubic coefficient. When the system is subjected to a periodic force, it gains enough energy to execute aperiodic jumps between the wells, giving rise to a complex fractal-like geometry. The emergence of this attractor is based on a tussle between two effects: the local exponential stretching of the trajectory (producing a sensitive dependence on the initial conditions) and the global folding due to energy dissipation.

The most widely used metrics to quantify chaotic behavior are the maximum Lyapunov exponent (MLE) and visual rendering of the Poincaré section. However, because the MLE is an asymptotic and globally averaged metric, the instantaneous mechanism of instability is inherently obscured by it. To look at this problem from a different perspective, we turn to differential geometry, which offers a robust alternative through Kosambi-Cartan-Chern (KCC) theory \citep{Boehmer_2012,Harko_2015}. The KCC theory is a differential geometric theory of the variational equations for the deviation of the whole trajectory to nearby ones. It demonstrates the stability of the dynamical system in the language of Finsler geometry by defining the paths as geodesics in a curved manifold. The stability of the system is then defined by Jacobi stability, and the nature of trajectories is mainly governed by the deviation curvature tensor. If the real parts of the eigenvalues of this tensor become positive, the system exhibits Jacobi instability, driving adjacent trajectories exponentially apart. A vast body of work can be identified based on the Jacobi stability of autonomous chaotic and hyperchaotic attractors with different types of equilibrium points \citep{chen2019jacobi,chen2020new,gupta2016jacobi,yamasaki2017kcc}. Also, KCC theory has been investigated in a hidden chaotic attractor \citep{roy2024kosambi}, where the basin of the attractor estimated from the instability exponent, a specific KCC metric originating from deviation vectors, shows a similar pattern to the basin calculated from the Lyapunov exponent. Besides, higher-order systems \citep{harko2016kosambi}, neuron dynamics \citep{yang2024dynamics}, and prey-predator systems \citep{mishra2021stability} have been found to be well explained in light of KCC theory. A recent article has discussed the connection of the Lyapunov exponent to the KCC metric \citep{yajima2021geometric}, where it has been observed that a change in the maximal Lyapunov exponent is related to a change in the average deviation curvature. Further the work~\citep{yamasaki2027decomposition} has established an exact decomposition
of the Lyapunov spectrum in terms of the KCC nonlinear connection and
deviation curvature.\\
In this paper, we focus on the spatial
distribution of Jacobi instability along the forced bistable Duffing strange
attractor and its relationship with finite-time trajectory stretching, examining it exclusively from the perspective of KCC theory. In the following section, we demonstrate the model followed by the KCC formulation of the duffing system. After that the KCC deviation vectors are calculated, which lead us to the instability exponent. Finally, the geometric interpretation of the chaotic strange motion is concluded by the numerical results.

\section{Model and Physical Perturbations}
\label{sec:model}

We consider the periodically forced bistable Duffing oscillator
\begin{equation}
    \ddot{x}+\gamma\dot{x}-\alpha x+\beta x^3
    =F\cos(\omega t+z_0),
    \label{eq:duffing}
\end{equation}
where $\gamma>0$ is the damping coefficient, $\alpha>0$ and $\beta>0$ determine the double-well restoring force, and $F$ and $\omega$ are the amplitude and angular frequency of the external forcing, respectively. The period of forcing is $T_f=2\pi/\omega$. In the analysis, $z_0$ is held fixed in comparing nearby physical trajectories.

The conservative part of Eq.~\eqref{eq:duffing} is associated with
the potential
\begin{equation}
    V(x)=-\frac{\alpha}{2}x^2+\frac{\beta}{4}x^4.
    \label{eq:potential}
\end{equation}
In the absence of forcing, the origin is the saddle separating the
two potential wells, whose minima occur at
$x_{\pm}=\pm\sqrt{\alpha/\beta}$. The corresponding mechanical
energy,
\begin{equation}
    E=\frac{1}{2}\dot{x}^{\,2}+V(x),
\end{equation}
satisfies, along a forced trajectory,
\begin{equation}
    \dot E=-\gamma\dot{x}^{\,2}
    +F\dot{x}\cos(\omega t+z_0).
    \label{eq:energy}
\end{equation}
Thus, damping continuously removes energy, whereas the forcing may
either supply or remove energy according to its phase relative to
the motion. Interwell transitions therefore rely on the complete time-dependent energy exchange. In particular, crossing the central barrier does not, on its own, distinguish a chaotic trajectory from a regular interwell response.

To place the periodically driven problem in an autonomous setting,
we introduce
\begin{equation}
    y=\dot{x},
    \qquad
    z=\omega t+z_0\pmod{2\pi}.
\end{equation}
The system then becomes
\begin{equation}
    \dot X=f(X),\qquad
    X=(x,y,z)^T,
    \label{eq:flow}
\end{equation}
with
\begin{equation}
    f(X)=
    \begin{pmatrix}
        y\\[1mm]
        -\gamma y+\alpha x-\beta x^3+F\cos z\\[1mm]
        \omega
    \end{pmatrix}.
\end{equation}
The dynamics evolves on
$\mathbb{R}^2\times S^1$. The additional coordinate $z$ represents
the phase of the external clock and should not be interpreted as an
additional mechanical degree of freedom.

Let us introduce the local force gradient which will be used later
\begin{equation}
    K(x)=\alpha-3\beta x^2=-V''(x).
    \label{eq:K}
\end{equation}
The Jacobian of the autonomous flow is then
\begin{equation}
    J(X)=
    \begin{pmatrix}
        0&1&0\\
        K(x)&-\gamma&-F\sin z\\
        0&0&0
    \end{pmatrix}.
    \label{eq:J}
\end{equation}

Consider now an infinitesimal perturbation
$u=(u_x,u_y,u_z)^T$ of a reference trajectory. Its linear evolution
is governed by
\begin{align}
    \dot u_x &=u_y, \nonumber\\
    \dot u_y &=K(x(t))u_x-\gamma u_y
               -F\sin z(t)\,u_z,
               \label{eq:variation}\\
    \dot u_z &=0. \nonumber
\end{align}
An important geometrical consideration is that although the phase perturbation $u_z$ is constant, and therefore does not evolve independently, it does contribute to the variational equation for the velocity perturbation $u_y$ (i.e. $u_z \ne 0$). However, any physical measure of chaos must compare nearby trajectories that are driven by identical external forces. This can be achieved by specifying that the phase perturbation satisfies the initial condition $u_z(t_0)=0$. In this case, the phase deviation will be identically zero for all time $u_z(t)=0$, which means that the Jacobi stability can be assessed purely within the physical subspace.

On this fixed-phase subspace, with
$v=(u_x,u_y)^T$, Eq.~\eqref{eq:variation} reduces to
\begin{equation}
    \dot v=A(t)v,
    \qquad
    A(t)=
    \begin{pmatrix}
        0&1\\
        K(x(t))&-\gamma
    \end{pmatrix}.
    \label{eq:A}
\end{equation}
Equivalently, if $\eta=u_x$,
\begin{equation}
    \ddot\eta+\gamma\dot\eta+
    \left[3\beta x^2(t)-\alpha\right]\eta=0.
    \label{eq:eta}
\end{equation}
Whilst there is no forcing in the equation~\eqref{eq:eta}, there is forcing in the reference trajectory $x(t)$. This will be important later in the analysis. The instantaneous deviation law provides the ability to move around within a region of the potential whilst the forcing controls how the trajectory moves between different regions of the potential.

For an initial perturbation $v_0=v(t_0)$, we define the finite-time
Lyapunov growth rate as
\begin{equation}
    \lambda_T(v_0)
    =
    \frac{1}{T}
    \ln
    \frac{\|v(t_0+T)\|}{\|v(t_0)\|}.
    \label{eq:lambdaT}
\end{equation}
For a generic initial direction having a nonzero component along
the leading Lyapunov direction,
\begin{equation}
    \lambda_{\max}
    =
    \lim_{T\rightarrow\infty}\lambda_T,
    \label{eq:mle}
\end{equation}
whenever the limit exists.

%

\section{KCC geometry of the autonomous Duffing flow}
\label{sec:kcc}

The KCC construction is naturally formulated for a system of
second-order differential equations~\citep{Boehmer_2012}. Following
the direct approach of Harko, Pantaragphong and Sabau for
first-order systems of arbitrary dimension~\citep{Harko_2015}, we
differentiate the autonomous flow~\eqref{eq:flow} and obtain
\begin{equation}
    \ddot X^i+2G^i(X,Y)=0,
    \qquad
    Y^i=\dot X^i,
    \label{eq:sode}
\end{equation}
where
\begin{equation}
    G^i=-\frac{1}{2}J^i{}_jY^j.
    \label{eq:Gcompact}
\end{equation}
Explicitly,
\begin{align}
    G^1&=-\frac{Y^2}{2},\nonumber\\
    G^2&=\frac{1}{2}
    \left[-K(x)Y^1+\gamma Y^2
    +F\sin z\,Y^3\right], \label{eq:G}\\
    G^3&=0.\nonumber
\end{align}

At this point it is important to distinguish the tangent coordinates
$Y^i$ from the original phase-space coordinates. The differentiated
system~\eqref{eq:sode} admits more solutions than the original
Duffing flow. Physical trajectories satisfy the additional
constraint
\begin{equation}
    Y=f(X),
    \label{eq:constraint}
\end{equation}
or
\begin{equation}
\begin{aligned}
    Y^1 &= y,\\
    Y^2 &= -\gamma y+\alpha x-\beta x^3+F\cos z,\\
    Y^3 &= \omega.
\end{aligned}
\label{eq:3_d model}
\end{equation}
Indeed, defining $C=Y-f(X)$ gives $\dot C=0$. The original Duffing
dynamics therefore occupies the invariant subset $C=0$ of the
second-order system. This constraint becomes equally important when
the deviation equations are considered.

The nonlinear connection follows directly from
Eq.~\eqref{eq:Gcompact},
\begin{equation}
    N^i{}_j=
    \frac{\partial G^i}{\partial Y^j}
    =-\frac{1}{2}J^i{}_j,
    \label{eq:Ndef}
\end{equation}
and hence
\begin{equation}
    N=
    \begin{pmatrix}
        0&-\frac12&0\\[1mm]
        -\frac{K}{2}&\frac{\gamma}{2}
        &\frac{F\sin z}{2}\\[1mm]
        0&0&0
    \end{pmatrix}.
    \label{eq:N}
\end{equation}
Since $N^i{}_j$ is independent of the tangent variables,
the Berwald connection vanishes,
\begin{equation}
    G^i{}_{jk}
    =
    \frac{\partial N^i{}_j}{\partial Y^k}
    =0.
\end{equation}

Using the convention
\begin{equation}
    \frac{D^2\xi^i}{dt^2}=P^i{}_j\xi^j,
    \label{eq:jacobi}
\end{equation}
with
\begin{equation}
    \frac{D\xi^i}{dt}
    =
    \dot\xi^i+N^i{}_j\xi^j,
\end{equation}
the second KCC invariant is
\begin{equation}
\begin{split}
    P^i{}_j={}&
    -2\frac{\partial G^i}{\partial X^j}
    -2G^\ell G^i{}_{j\ell}
    +Y^\ell
    \frac{\partial N^i{}_j}{\partial X^\ell}\\
    &+N^i{}_\ell N^\ell{}_j
    +\frac{\partial N^i{}_j}{\partial t}.
\end{split}
    \label{eq:Pgeneral}
\end{equation}
For the present autonomous system, the last term vanishes, and the zero Berwald connection considerably simplifies the calculation.
On the physical manifold $Y=f(X)$ one obtains
\begin{equation}
    P=\frac{1}{2}\dot J+\frac{1}{4}J^2,
    \label{eq:Pidentity}
\end{equation}
which is the trajectory form of the general expression of
\cite{Harko_2015} (Proposition~1 there): the Hessian term of
that expression, contracted with the tangent vector, equals
$\tfrac12\dot J$ along a solution. At a fixed point it reduces to
$P=\tfrac14J^2$, so that the curvature eigenvalues are the squares of
the eigenvalues of the Jacobian~\citep{Harko_2015}.
The explicit curvature matrix is therefore
\begin{equation}
\begingroup
\setlength{\arraycolsep}{3pt}
\renewcommand{\arraystretch}{1.15}
P=
\begin{pmatrix}
\tfrac{K}{4}
&
-\tfrac{\gamma}{4}
&
-\tfrac{F\sin z}{4}
\\[1mm]
-3\beta xy-\tfrac{\gamma K}{4}
&
\tfrac{K+\gamma^2}{4}
&
\begin{aligned}[c]
-\tfrac{F\omega\cos z}{2}+\tfrac{\gamma F\sin z}{4}
\end{aligned}
\\[1mm]
0&0&0
\end{pmatrix}.
\endgroup
\label{eq:P}
\end{equation}
Details of this evaluation are collected in
Appendix~\ref{app:deviation_curvature}.

There are several points regarding the Eq.~\eqref{eq:P} to note. The oscillator has a smooth dependence on the orbit described by $x(t)$, $y(t)$. Further, the third column maintains the information regarding the phase shift through the presence of the driving $F$. The third row is identically zero meaning there will be one zero curvature eigenvalue. The normal requirement that all eigenvalues of $P$ have negative real parts~\citep{Boehmer_2012,Harko_2015} would be misleading for the entire 3D system~\eqref{eq:flow}. The higher dimensional flow cannot be Jacobi stable in this sense regardless of the dynamics. This is similar to the results found in \cite{Harko_2015} where we see that steady states of odd dimensional first order systems cannot be Jacobi stable. This is due to the real eigenvalue of the Jacobian causing a non-negative eigenvalue of $P=\tfrac14J^2$. For the three dimensional Duffing flow this issue occurs for all trajectories, rather than just equilibria (which the suspension does not have). This is caused by the phase direction giving rise to an identically zero curvature eigenvalue.

For the oscillator the transversal (or normal) projection of the deviation curvature tensor
\begin{equation}
    P_\perp=
    \begin{pmatrix}
    K/4&-\gamma/4\\[1mm]
    -3\beta xy-\gamma K/4&(K+\gamma^2)/4
    \end{pmatrix},
\end{equation}
we obtain
\begin{equation}
    \operatorname{tr}P_\perp
    =\frac{2K+\gamma^2}{4},
    \qquad
    \det P_\perp
    =\frac{K^2}{16}
    -\frac{3\gamma\beta xy}{4}.
    \label{eq:Ptrdet}
\end{equation}
Although these quantities provide the curvatures at each point,
they cannot directly be associated with the Lyapunov exponents.These measure growth in the direction of an evolving trajectory, while the eigenvalues of $P_\perp$ measure local deviation curvatures.

\section{KCC deviations and instability exponent}
\label{sec:deviation}

The distinction between the enlarged second-order system and the
original Duffing flow becomes particularly important at the level
of deviations. Linearization of Eq.~\eqref{eq:sode} gives
\begin{equation}
    \ddot\xi^i
    +2N^i{}_j\dot\xi^j
    +2\frac{\partial G^i}{\partial X^j}\xi^j=0.
    \label{eq:ordinaryKCC}
\end{equation}
Along a physical reference trajectory this can be written compactly
as
\begin{equation}
    \ddot\xi-J\dot\xi-\dot J\,\xi=0.
    \label{eq:matrixdev}
\end{equation}
The component equations are
\begin{equation}
\begin{split}
    \ddot\xi^1&-\dot\xi^2=0,\\
    \ddot\xi^2&-K\dot\xi^1+\gamma\dot\xi^2
        +6\beta xy\,\xi^1\\
        &+F\sin z\,\dot\xi^3\\
        &+F\omega\cos z\,\xi^3=0,\\
    \ddot\xi^3&=0.
\end{split}
\label{eq:xi_components}
\end{equation}
These equations possess six independent initial data. However
the variational problem for the physical problem has only three.
The extra solutions result due to there being trajectories in
the differentiated system which do not satisfy $Y = f(X)$.\\
The appropriate restriction follows by varying the physical
constraint. Defining
\begin{equation}
    r=\dot\xi-J\xi,
    \label{eq:r}
\end{equation}
Eq.~\eqref{eq:matrixdev} immediately gives
\begin{equation}
    \dot r=0.
\end{equation}
Hence the initial condition
\begin{equation}
    \dot\xi(t_0)=J(t_0)\xi(t_0)
    \label{eq:initialconstraint}
\end{equation}
is preserved by the KCC deviation dynamics. It selects precisely
those deviations tangent to the original Duffing flow.

For a fixed forcing phase we additionally impose
$\xi^3(t_0)=0$. The constraint then gives
$\xi^3(t)=0$ and $\dot\xi^3(t)=0$, and the remaining components
satisfy
\begin{equation}
    \dot\xi^1=\xi^2,
    \qquad
    \dot\xi^2=K(x(t))\xi^1-\gamma\xi^2.
    \label{eq:physicalxi}
\end{equation}
Thus the physically admissible KCC deviation obeys exactly the same
linear evolution as the fixed-phase variational perturbation in
Eq.~\eqref{eq:A}. This correspondence is a consequence of the
invariant tangent constraint, rather than an empirical similarity
between the two numerical calculations.

The separation of neighboring trajectories is measured by the
magnitude of the deviation vector,
$\|\boldsymbol{\xi}(t)\|
=\sqrt{\xi_1^2(t)+\xi_2^2(t)+\xi_3^2(t)}$.
Its asymptotic exponential growth rate defines the instability
exponent
\begin{equation}
    \delta
    =\lim_{t\to\infty}\frac{1}{t-t_0}
    \ln\left[
        \frac{\sqrt{\xi_1^2(t)+\xi_2^2(t)+\xi_3^2(t)}}
             {\sqrt{\xi_1^2(t_0)+\xi_2^2(t_0)+\xi_3^2(t_0)}}
    \right],
    \label{eq:instability_exponent}
\end{equation}
provided the limit exists and the initial deviation is nonzero.
Positive values indicate exponential growth while negative
values indicate exponential decay. For physically meaningful
perturbations with the same forcing phase we have
$\xi_3(t)=0$, so that this expression only depends on the displacement
and velocity components. If the initial deviation has a component
in the leading Lyapunov subspace then this growth rate will be
equal to the maximum fixed-phase Lyapunov exponent (under the
regularity conditions established above).
Note that $\delta_T$ is not an eigenvalue of the curvature tensor $P$ but is instead a growth exponent calculated from the evolution of the deviation equation.

For matched initial deviations and the same norm,
Eqs.~\eqref{eq:A} and \eqref{eq:physicalxi} give
\begin{equation}
    \delta_T=\lambda_T
    \qquad (T>0).
    \label{eq:finiteEquality}
\end{equation}
Consequently, provided that the leading Lyapunov exponent exists
and the initial perturbation has a nonzero component along its
leading direction,
\begin{equation}
    \boxed{
    \delta
    \equiv
    \lim_{T\rightarrow\infty}\delta_T
    =
    \lambda_{\max}.
    }
    \label{eq:main}
\end{equation}
A detailed description of the assumptions made, and a proof of
Eq.~\eqref{eq:main} and generalization to uniformly equivalent
norms can be found in Appendix ~\ref{app:equivalence}.

Equation~\eqref{eq:main} shows the desired relationship. It does
not claim that the Lyapunov exponent can be interpreted as an
eigenvalue of the deviation curvature tensor. The pointwise Jacobi curvature and asymptotic trajectory growth are independent concepts. What it does show is that the accumulated growth of the KCC deviation restricted to the physical tangent space is induced by the same variational dynamics as the conventional Lyapunov perturbation.

\section{Geometric interpretation of the driven motion}
\label{sec:interpretation}

A useful complementary view can be obtained without introducing the
autonomous phase coordinate. Equation~\eqref{eq:duffing} itself can
be written as
\begin{equation}
    \ddot x+2G(x,\dot x,t)=0,
\end{equation}
where
\begin{equation}
    G(x,\dot x,t)
    =
    \frac12
    \left[
    \gamma\dot x-\alpha x+\beta x^3
    -F\cos(\omega t+z_0)
    \right].
\end{equation}
For this scalar representation,
\begin{equation}
    N=\frac{\partial G}{\partial\dot x}
    =\frac{\gamma}{2},
\end{equation}
and the Berwald connection again vanishes. The scalar deviation
curvature is
\begin{equation}
    p(x)
    =
    \alpha-3\beta x^2+\frac{\gamma^2}{4}
    =
    -V''(x)+\frac{\gamma^2}{4}.
    \label{eq:scalarP}
\end{equation}
The corresponding Jacobi equation can be expressed as
\begin{equation}
    \left(
    \frac{d}{dt}+\frac{\gamma}{2}
    \right)^2\eta
    =
    p(x(t))\eta,
    \label{eq:scalarjacobi}
\end{equation}
which is algebraically identical to the physical variational
equation~\eqref{eq:eta}. The scalar curvature has a simple
algebraic meaning. For the matrix $A(t)$ of Eq.~\eqref{eq:A},
$(\operatorname{tr}A)^2-4\det A=\gamma^2+4K$, so that
\begin{equation}
    4p(x)=(\operatorname{tr}A)^2-4\det A .
    \label{eq:p_discriminant}
\end{equation}
This is the instantaneous discriminant of the fixed-phase
variational matrix. It extends to an arbitrary point of a driven
trajectory the result of B\"ohmer, Harko and Sabau, who showed that
for a planar system reduced to a single second-order equation, $4P$
evaluated at a fixed point equals the discriminant of the Jacobian,
so that the fixed point is Jacobi stable if and only if this
discriminant is negative~\citep{Boehmer_2012}.

\begin{figure}[p]
  \centering
  \includegraphics[width=\textwidth]{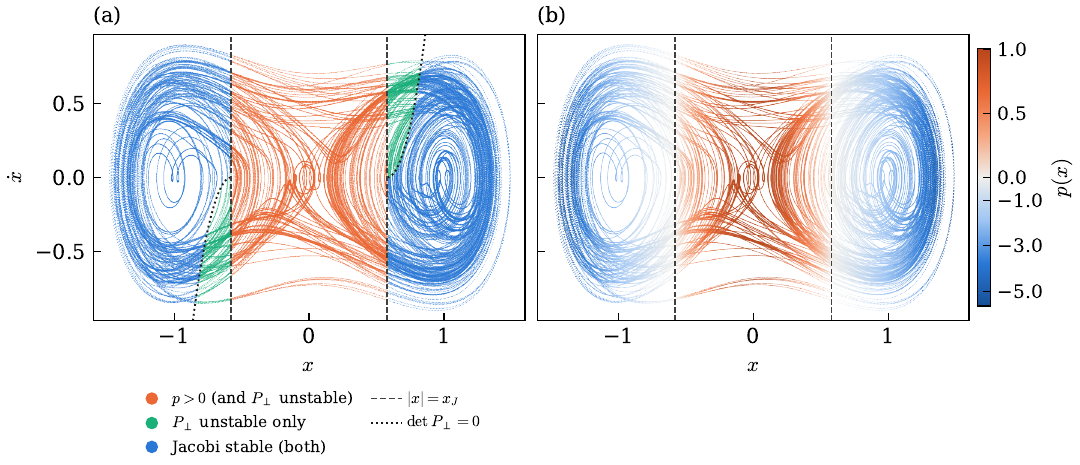}
  \caption{Jacobi geometry along the chaotic attractor at $F=0.2695$, $\omega=1.2687$ ($300$ forcing periods after a transient of $200$ periods from $(1,0)$, $400$ samples per period, tolerances $10^{-10}/10^{-12}$). (a) Points of the attractor classified by the scalar curvature $p(x)$ of Eq.~\eqref{eq:scalarP} and by the mechanical block $P_\perp$ of the suspended tensor: Jacobi unstable in both representations (orange), unstable for $P_\perp$ only (green) and Jacobi stable in both (blue). No point has $p>0$ with $P_\perp$ stable. The trajectory spends $33\%$ of its time in the common unstable band, $7\%$ in the $P_\perp$-only lobes and $60\%$ in the common stable region. Dotted curves mark $\det P_\perp=0$, i.e.\ $K^2=12\gamma\beta xy$, from Eq.~\eqref{eq:Ptrdet}. (b) The same attractor colored by the value of $p(x)$ on a diverging scale centered at zero. In both panels, dashed lines mark the Jacobi boundaries $|x|=x_J=0.5790$.}
  \label{fig:attractor_geometry_panels}
\end{figure}

The curvature changes sign at
\begin{equation}
    |x|=x_J,
    \qquad
    x_J=
    \sqrt{
    \frac{\alpha+\gamma^2/4}{3\beta}
    }.
    \label{eq:xJ}
\end{equation}
Hence $p(x)>0$ in the central interval $|x|<x_J$, which surrounds
the saddle region of the underlying double-well potential. This
gives a simple geometric picture of why passages through the
central part of the potential can contribute strongly to trajectory
separation. Figure~\ref{fig:attractor_geometry_panels}(b) shows this
partition on a chaotic attractor: the interwell sheets cross the
Jacobi-unstable band $|x|<x_J$, while the windings around the
potential minima lie in the Jacobi-stable regions $|x|>x_J$.

Some care is nevertheless required in interpreting this local criterion. Introducing
\begin{equation}
    \eta(t) = e^{-\gamma(t-t_0)/2}q(t)
\end{equation}
transforms Eq.~\eqref{eq:scalarjacobi} into
\begin{equation}
    \ddot q = p(x(t))q.
    \label{eq:q}
\end{equation}
For a locally frozen coefficient, $p>0$ yields hyperbolic growth and decay in the transformed variable $q$, whereas $p<0$ produces oscillatory behavior. However, the physical perturbation $\eta$ retains the damping factor $e^{-\gamma t/2}$, giving the frozen characteristic rates
\begin{equation}
    s_{\pm} = -\frac{\gamma}{2} \pm \sqrt{\frac{\gamma^2}{4}+K} = -\frac{\gamma}{2} \pm \sqrt{p},
    \label{eq:frozen}
\end{equation}
where $p = K + \gamma^2/4$. Consequently, positive deviation curvature does not guarantee physical exponential growth. In damped systems, the standard interpretation of Jacobi instability as exponential growth~\citep{Boehmer_2012} applies to the KCC-covariant variable $q$---since $(d/dt+\gamma/2)\eta = e^{-\gamma(t-t_0)/2}\dot q$---rather than to the physical separation $\eta$. For instance, when $-\gamma^2/4 < K < 0$, we have $p>0$ while both physical rates remain negative. The sign of $p$ therefore distinguishes locally hyperbolic ($p>0$, real rates) from locally rotating ($p<0$, complex rates) deviations, rather than growth from decay. True local growth ($s_+>0$) requires the stronger condition $K>0$, i.e.,
\begin{equation}
    |x|<x_K,
    \qquad
    x_K=\sqrt{\frac{\alpha}{3\beta}},
    \label{eq:xK}
\end{equation}
bounded by the inflection points $\pm x_K$ of $V(x)$. The annulus $x_K < \vert{}x\vert{} < x_J$ is thus Jacobi unstable yet locally contracting. Because $x_J^2-x_K^2=\gamma^2/(12\beta)$, its width scales quadratically with damping, $x_J-x_K \simeq \gamma^2/(24\beta x_K)$. For the parameters in Sec.~\ref{sec:results} ($\alpha=\beta=1$, $\gamma=0.15$), this width is only $1.6\times10^{-3}$ ($x_K\simeq0.5774$, $x_J\simeq0.5790$). In the weakly damped regime, the sign of $p$ is therefore an accurate practical indicator of where local stretching is possible.

The Jacobi partition also depends on the chosen second-order representation, and the scalar curvature $p(x)$ differs from the curvature of the full three-dimensional system. Restricting Eq.~\eqref{eq:Pidentity} to the physical subspace yields
\begin{equation}
    P_\perp=\frac14A^2+\frac12\dot A,
    \qquad
    \dot A=
    \begin{pmatrix}
        0&0\\
        -6\beta xy&0
    \end{pmatrix},
    \label{eq:PperpA}
\end{equation}
where $A$ is the fixed-phase variational matrix of Eq.~\eqref{eq:A}. At the turning points ($y=0$), $\dot A$ vanishes and the eigenvalues of $P_\perp$ reduce to
\begin{equation}
    \mu_\pm = \frac{s_\pm^2}{4} = \frac14\left(\sqrt{p}\mp\frac{\gamma}{2}\right)^2,
    \label{eq:mu_turning}
\end{equation}
which are the squares of the frozen rates in Eq.~\eqref{eq:frozen}. This extends the fixed-point relation $P=\tfrac14J^2$~\citep{Harko_2015} to every turning point of the driven trajectory. Both eigenvalues are non-negative whenever $p>0$ regardless of the sign of $s_\pm$, confirming in three dimensions that Jacobi instability signals hyperbolicity rather than growth. Away from turning points, $\dot A$ introduces velocity dependence.\\
Conversely, the dissipation in the system is independent of position in phase space. As the divergence is, volumes in phase space are uniformly contracted by a factor of . On the constant subspaces of phase space, the trace of is given by, $\mathrm{Tr}[A(t)] = -\gamma$, giving a total volume scaling in these subspaces of $\det\Phi(t,t_0)=e^{-\gamma(t-t_0)}$ for the fundamental matrix
of Eq.~\eqref{eq:A}. The two fixed-phase Lyapunov exponents
therefore satisfy
\begin{equation}
    \lambda_1+\lambda_2=-\gamma,
    \qquad
    \lambda_{\max}\geq-\frac{\gamma}{2},
    \label{eq:sum}
\end{equation}
Note that in the case of equal exponents (such as in stable periodic behavior with complex conjugate Floquet multipliers), the above equations are equivalent. Therefore, from Equation \eqref{eq:main}, the KCC instability exponent must be similarly bounded. In the event that the maximum Lyapunov exponent is positive, there will always be a transverse Lyapunov exponent, with value $\lambda_2 = -\gamma - \lambda_{\max}$, which has a larger magnitude. The stretching and contracting effects in different directions are very unbalanced, meaning that the attractor exhibits fractal properties.
Importantly, the drive plays an important role in determining the behavior of trajectories. The drive does not affect $p(x)$ but determines how quickly a trajectory enters the central region of phase space, for how long it remains in there, and how it exits back to either potential well. Consequently, chaotic trajectories experience complex sequences of varying local geometries. The long-term instability seen is therefore due to the complex history of the trajectory.
Considerations on the importance of the strange attractor can also be made. Although local regions of positive curvature in phase space may coincide with favorable separation, it should not be considered as causing the phase space to fold. Folding and reinjection are inherent to the bounded nonlinear flow of the system. In this case, they complement the local expansion and contraction of phase space (Equation \eqref{eq:sum}). A better interpretation of the strange attractor is that it develops from many occurrences of local expansion/contraction and nonlinear return in the long term.

\clearpage

\begin{figure}[p]
  \centering
  \begin{minipage}[t]{0.48\textwidth}
    \centering
    \includegraphics[width=\linewidth]{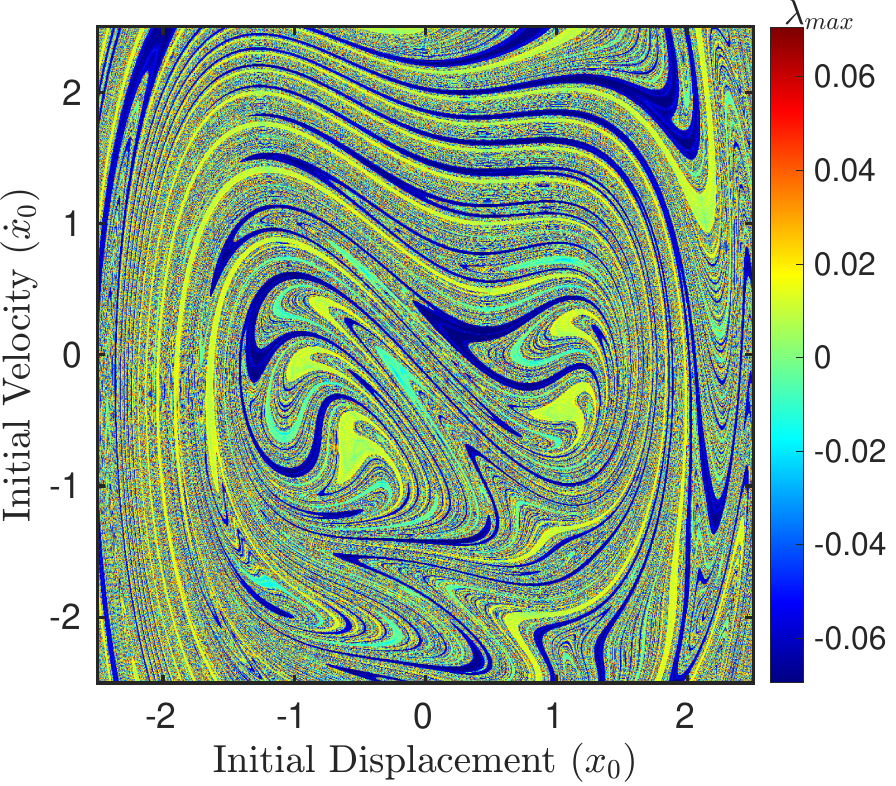}
    \par\smallskip{\small \textbf{(a)} Lyapunov exponent.}
  \end{minipage}\hfill
  \begin{minipage}[t]{0.48\textwidth}
    \centering
    \includegraphics[width=\linewidth]{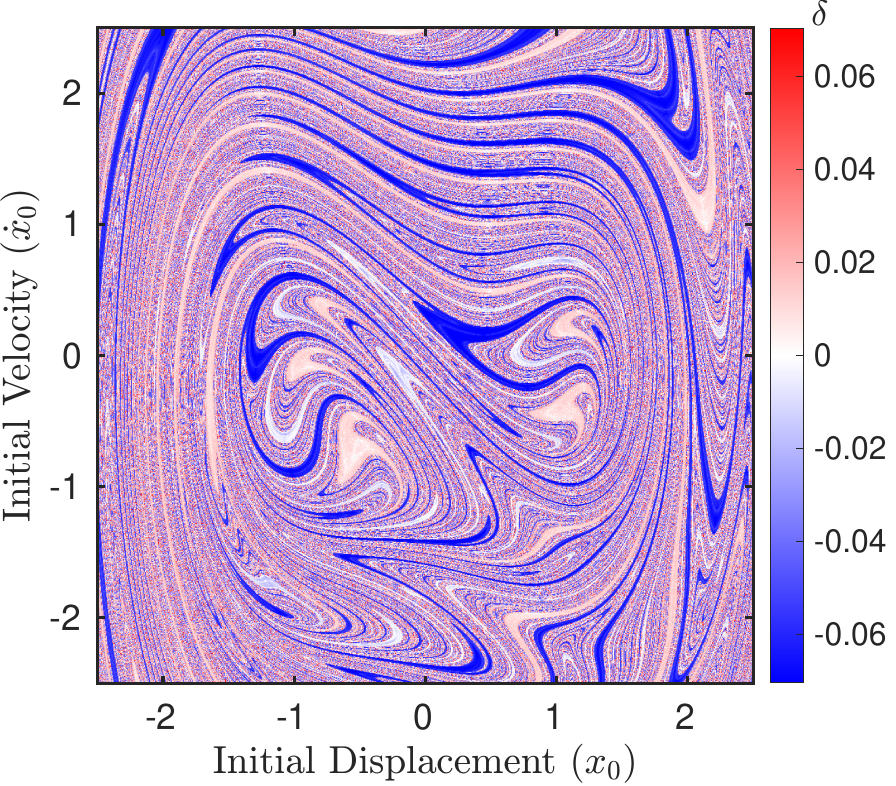}
    \par\smallskip{\small \textbf{(b)} KCC instability exponent.}
  \end{minipage}
  \caption{Initial-condition exponent maps at $F=0.2495$, $\omega=1.2687$: (a) finite-time maximal Lyapunov exponent and (b) finite-time KCC instability exponent $\delta$, evaluated on a $1000\times1000$ grid of initial conditions $(x_0,\dot x_0)\in[-2.5,2.5]^2$ at $t=0$. Each value is the average growth over the first $100$ forcing periods, with renormalization once per period and no transient discarded (tolerances $10^{-6}/10^{-8}$). The color axis is clipped at the 1st and 99th percentiles in (a) and set symmetric about zero, at $\pm$ the 99th percentile of $\delta$, in (b).}
  \label{fig:basins_mle_kcc}
\end{figure}

\begin{figure}[p]
  \centering
  \begin{minipage}[t]{0.48\textwidth}
    \centering
    \includegraphics[width=\linewidth]{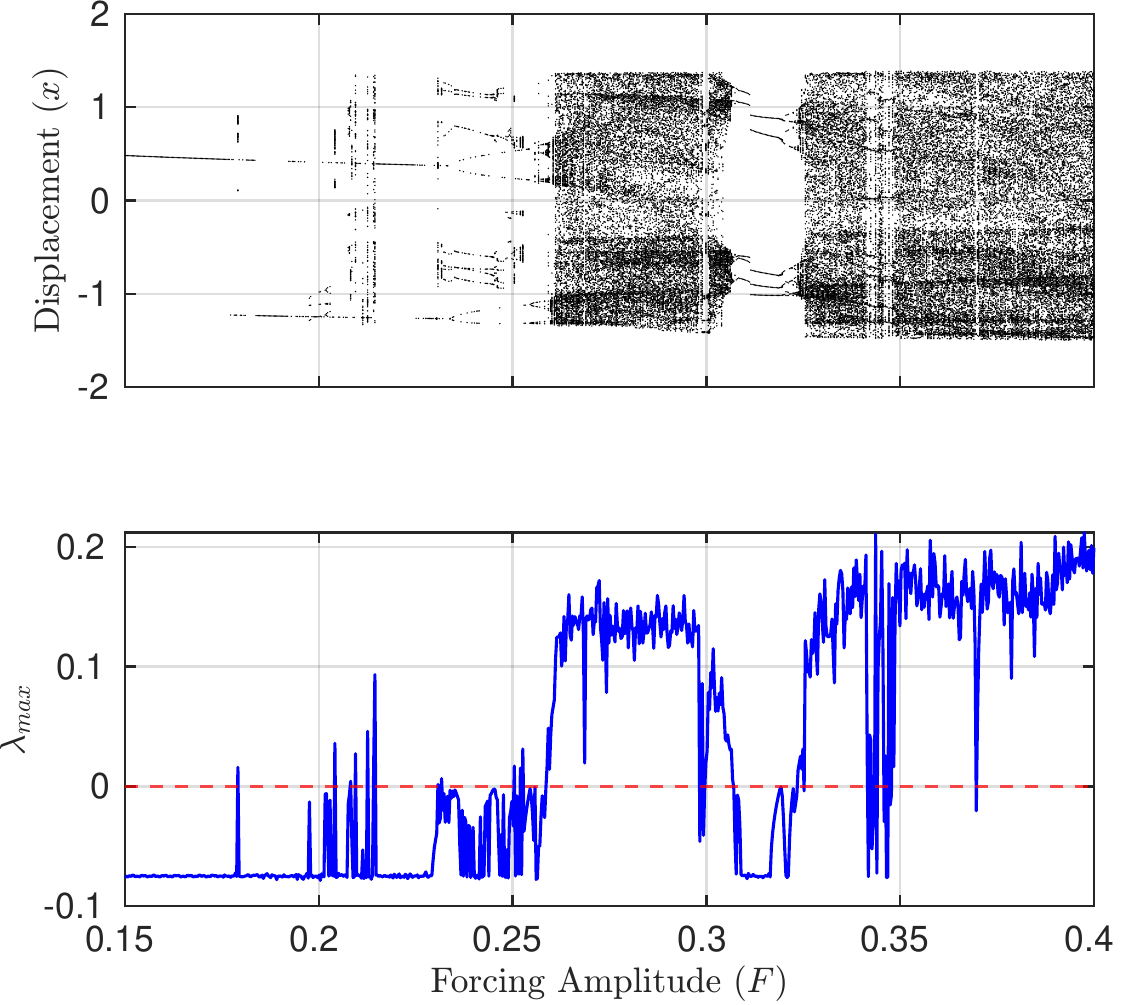}
    \par\smallskip{\small \textbf{(a)} Lyapunov exponent.}
  \end{minipage}\hfill
  \begin{minipage}[t]{0.48\textwidth}
    \centering
    \includegraphics[width=\linewidth]{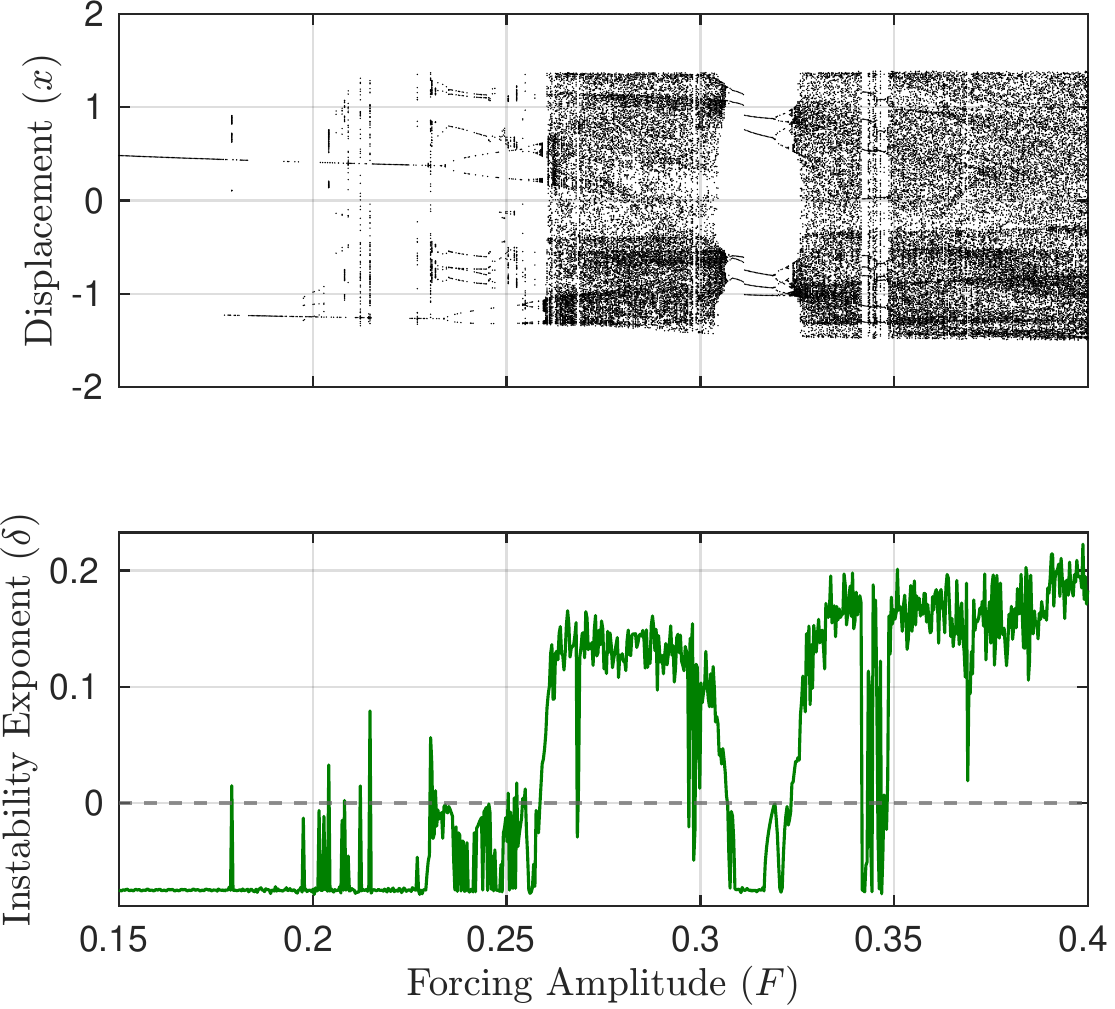}
    \par\smallskip{\small \textbf{(b)} KCC instability exponent.}
  \end{minipage}
  \caption{Bifurcation diagrams at $\omega=1.2687$ for $800$ equally spaced values of $F\in[0.15,0.40]$, each started from $(x_0,\dot x_0)=(1,0)$ at $t=0$ (no parameter continuation). Upper panels: stroboscopic samples $x(nT_f)$ over $150$ forcing periods after a transient of $100$ periods. Lower panels: (a) maximal Lyapunov exponent and (b) KCC instability exponent, both averaged over the same $150$ periods with renormalization once per period (tolerances $10^{-6}/10^{-8}$). The flat level at $-0.075$ is the bound $-\gamma/2$ of Eq.~\eqref{eq:sum}.}
  \label{fig:bifurcation_mle_kcc}
\end{figure}

\begin{figure}[p]
  \centering
  \begin{minipage}[t]{0.48\textwidth}
    \centering
    \includegraphics[width=\linewidth]{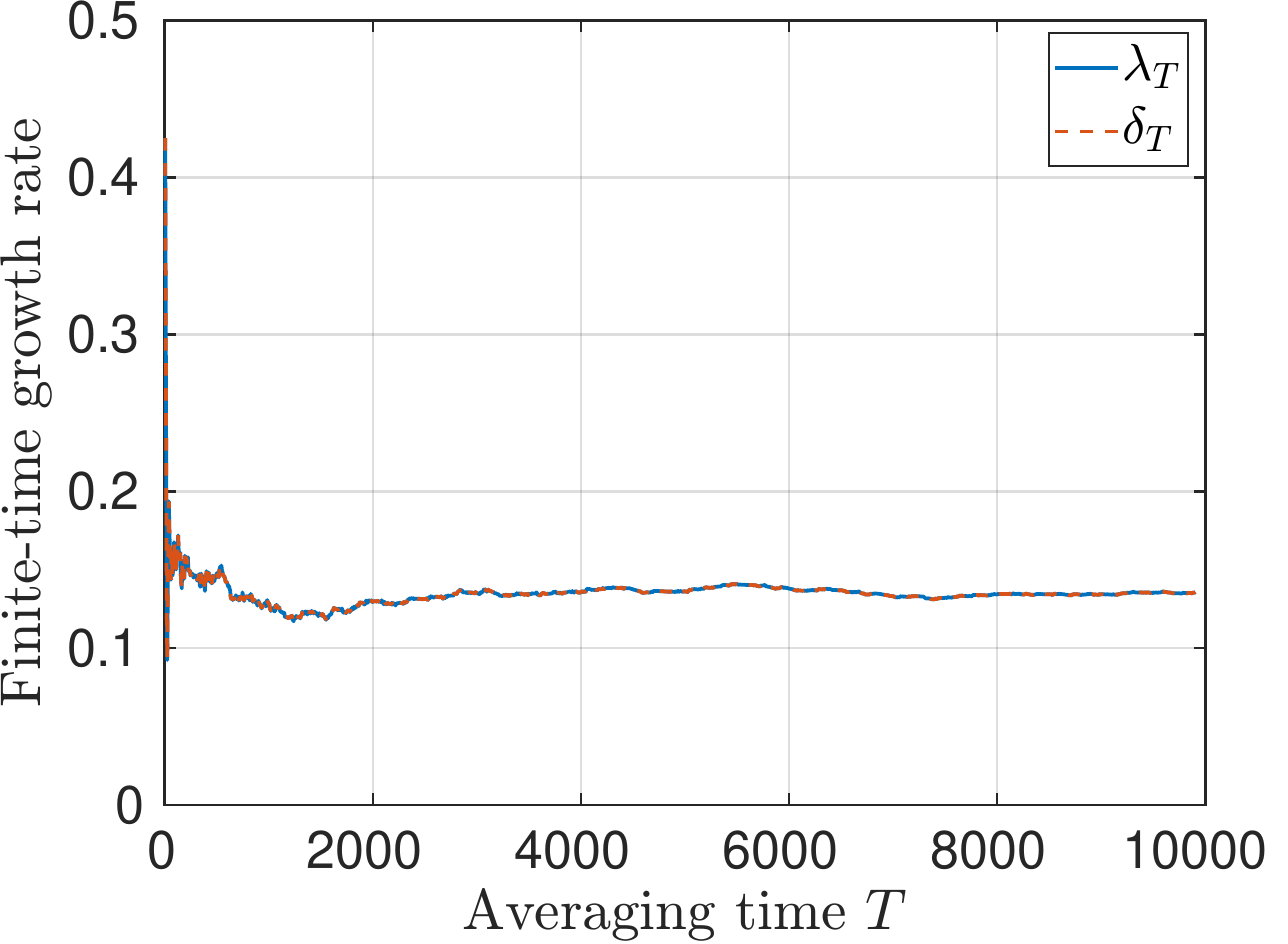}
    \par\smallskip{\small \textbf{(a)} Running averages.}
  \end{minipage}\hfill
  \begin{minipage}[t]{0.48\textwidth}
    \centering
    \includegraphics[width=\linewidth]{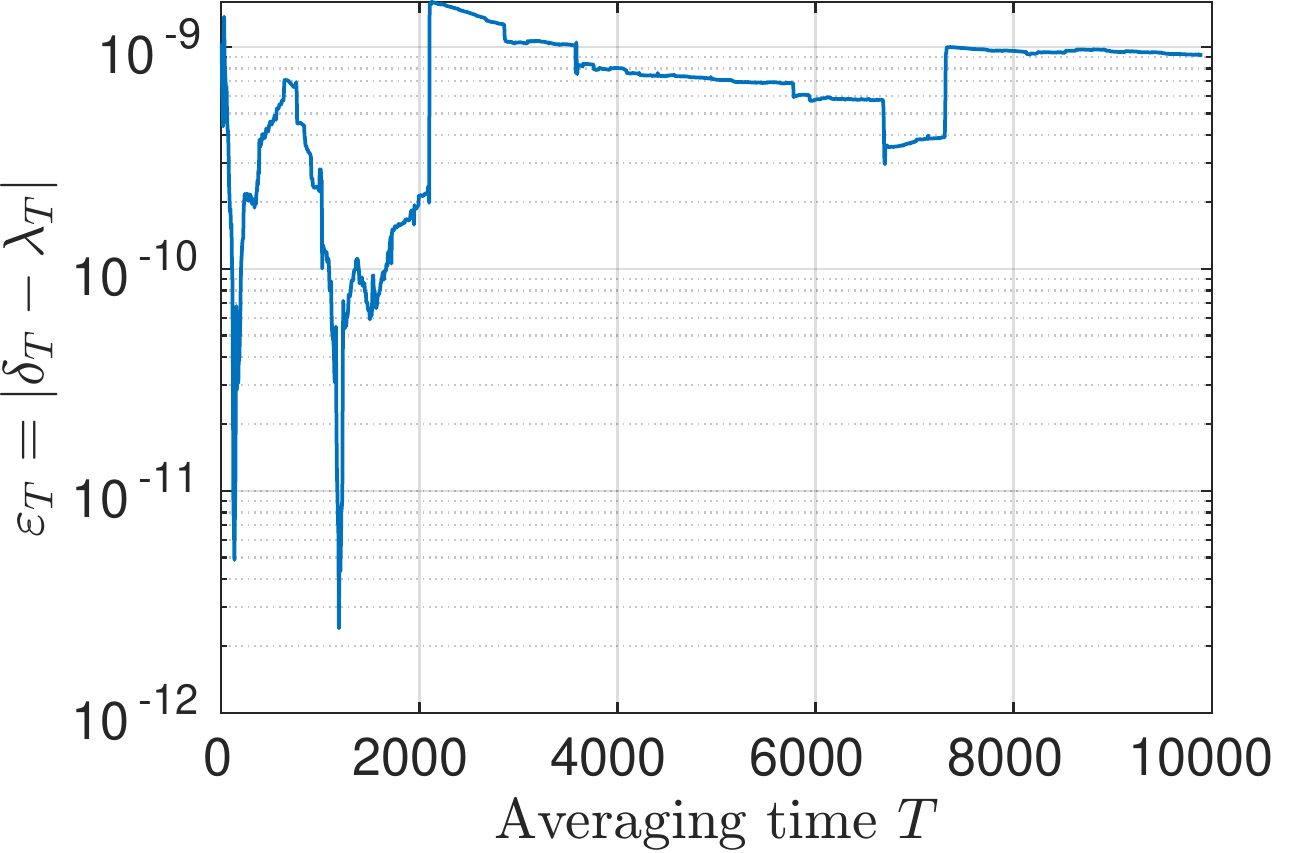}
    \par\smallskip{\small \textbf{(b)} Convergence error.}
  \end{minipage}
  \caption{Convergence of the two exponents along the same chaotic trajectory at $F=0.2695$, $\omega=1.2687$, after a transient of $550$ forcing periods from $(1,0)$: (a) running averages $\widehat{\lambda}_T$ and $\widehat{\delta}_T$ of Eq.~\eqref{eq:numlambda} over $2000$ periods ($T\simeq9.9\times10^3$), with renormalization once per period, and (b) the discrepancy $\varepsilon_T$ of Eq.~\eqref{eq:error}. Initial deviation $(10^{-8},0)$; tolerances $10^{-9}/10^{-11}$.}
  \label{fig:convergence_lambda_delta_error}
\end{figure}

\begin{figure}[p]
  \centering
  \begin{minipage}[t]{0.48\textwidth}
    \centering
    \includegraphics[width=\linewidth]{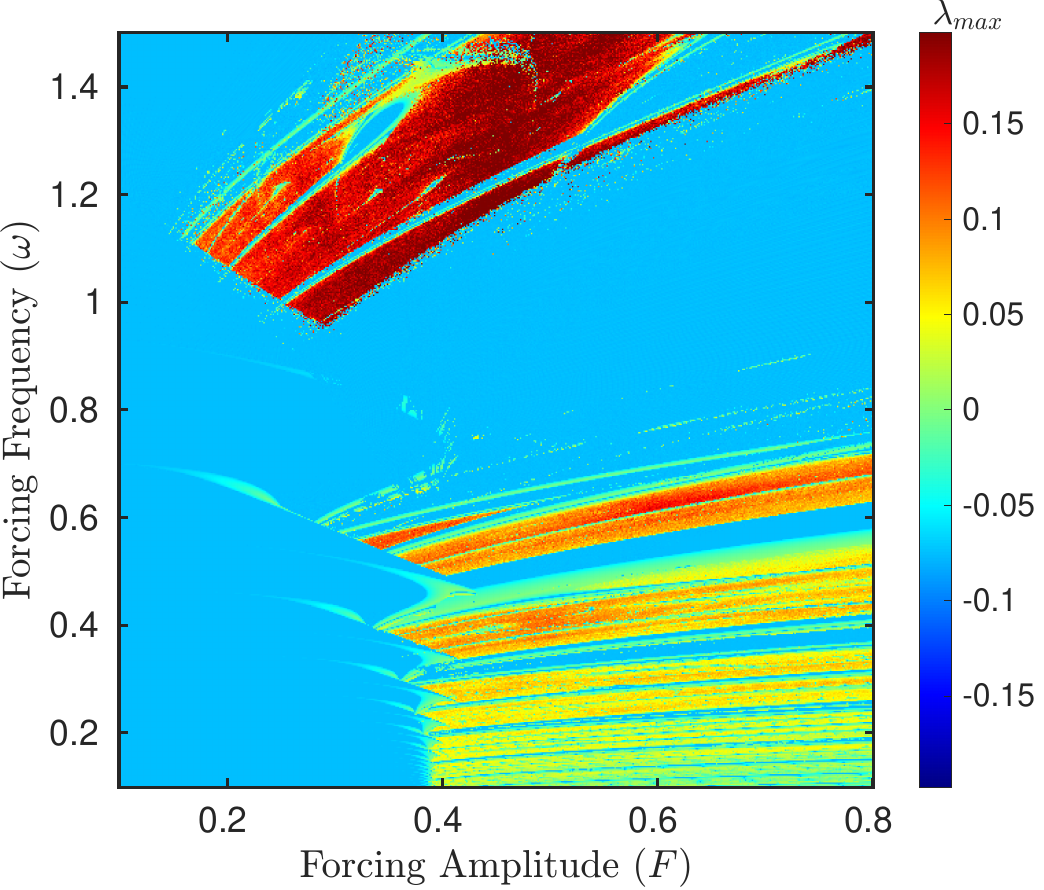}
    \par\smallskip{\small \textbf{(a)} Lyapunov exponent.}
  \end{minipage}\hfill
  \begin{minipage}[t]{0.48\textwidth}
    \centering
    \includegraphics[width=\linewidth]{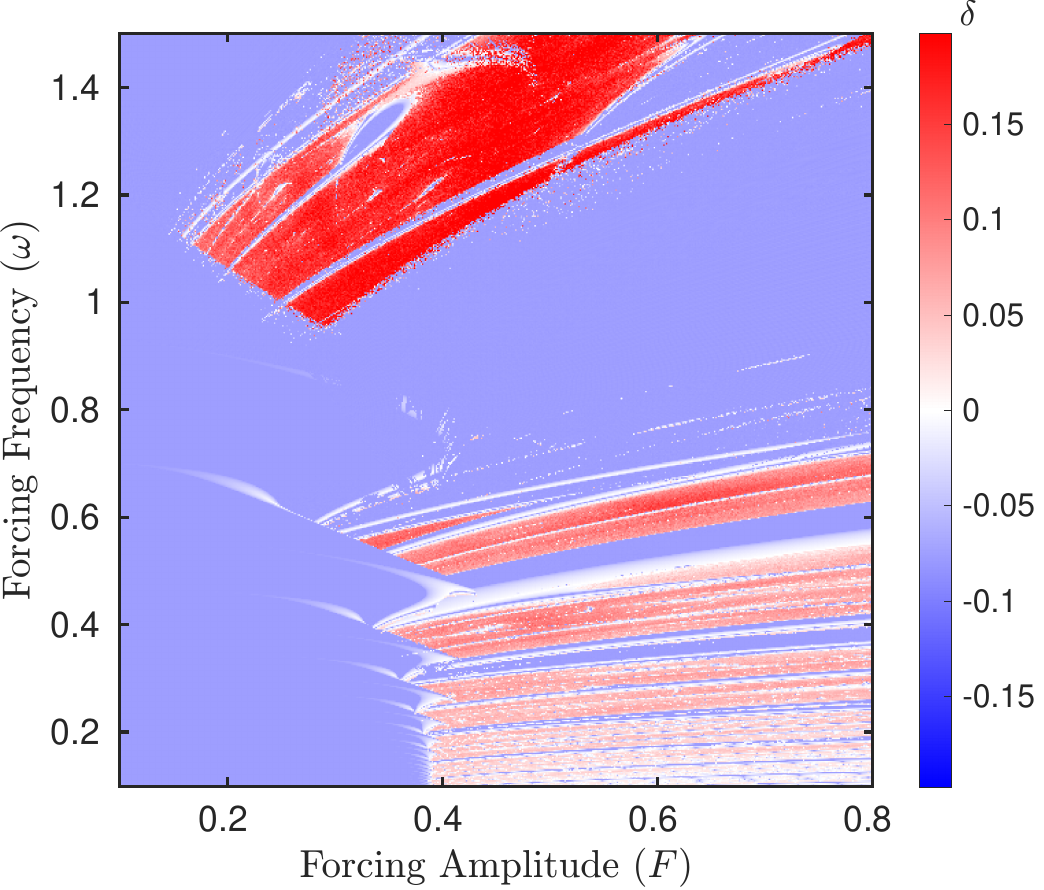}
    \par\smallskip{\small \textbf{(b)} KCC instability exponent.}
  \end{minipage}
  \caption{Exponent maps in the forcing-amplitude--frequency plane on a $550\times550$ grid, $F\in[0.1,0.8]$, $\omega\in[0.1,1.5]$: (a) maximal Lyapunov exponent and (b) KCC instability exponent. At every grid point the trajectory starts from $(1,0)$, and the exponent is averaged over $100$ forcing periods after a transient of $80$ periods (tolerances $10^{-6}/10^{-8}$). Both panels resolve a broad positive-growth region at higher frequencies and corresponding inclined bands at lower frequencies. Colors represent the numerical exponent values on the respective scales. The maps characterize the trajectories selected by the numerical initialization procedure and do not by themselves enumerate coexisting attractors.}
  \label{fig:parameter_plane_mle_kcc}
\end{figure}

\begin{figure}[p]
  \centering
  \includegraphics[width=\textwidth]{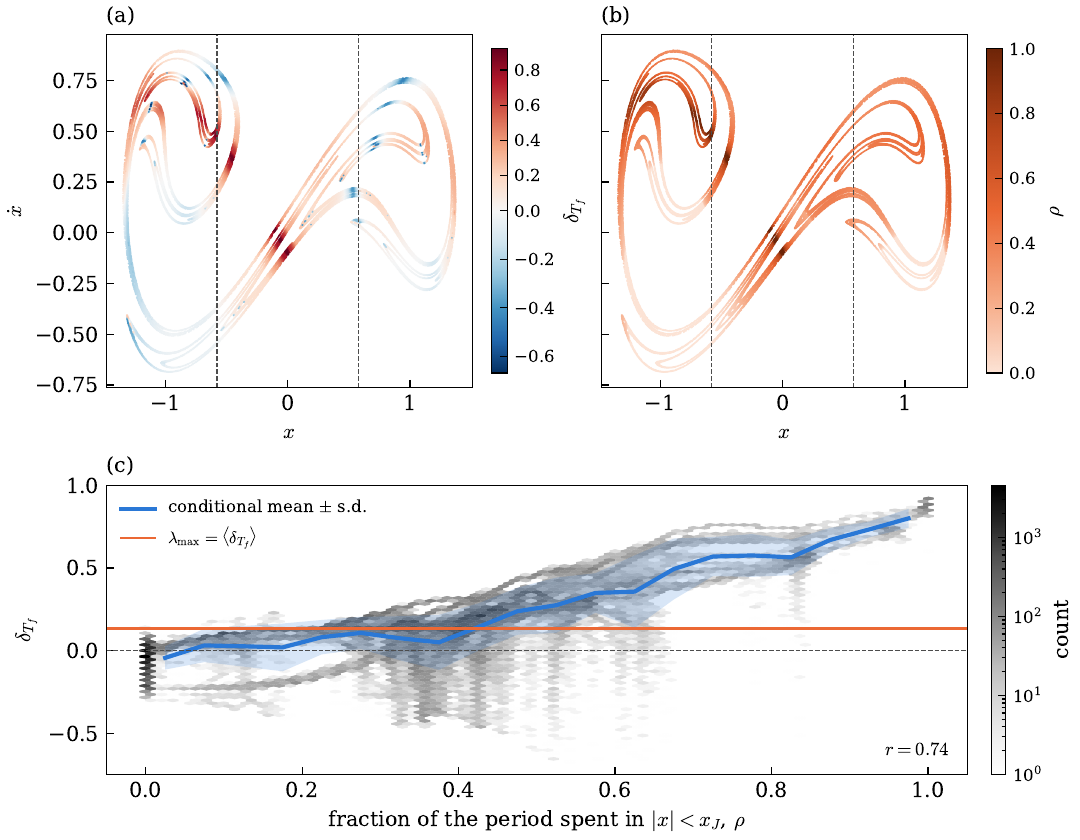}
  \caption{Stroboscopic Poincar\'e section ($z=0$) of the chaotic attractor at $F=0.2695$, $\omega=1.2687$ ($10^5$ points from $400$ trajectories started near $(1,0)$; $250$ recorded periods after $300$ transient periods). (a) One-period KCC growth rate $\delta_{T_f}$, whose mean equals $\lambda_{\max}$. (b) Fraction $\rho$ of the following period spent in $|x|<x_J$ (dashed lines). (c) Joint distribution of $(\rho,\delta_{T_f})$ with conditional mean $\pm$ one standard deviation; $r$ is the Pearson correlation coefficient.}
  \label{fig:poincare_growth}
\end{figure}

\clearpage

\section{Numerical Comparison}
\label{sec:results}

\begin{figure}[t]
    \centering
    \begin{minipage}[t]{0.32\textwidth}
        \centering
        \includegraphics[width=\linewidth]{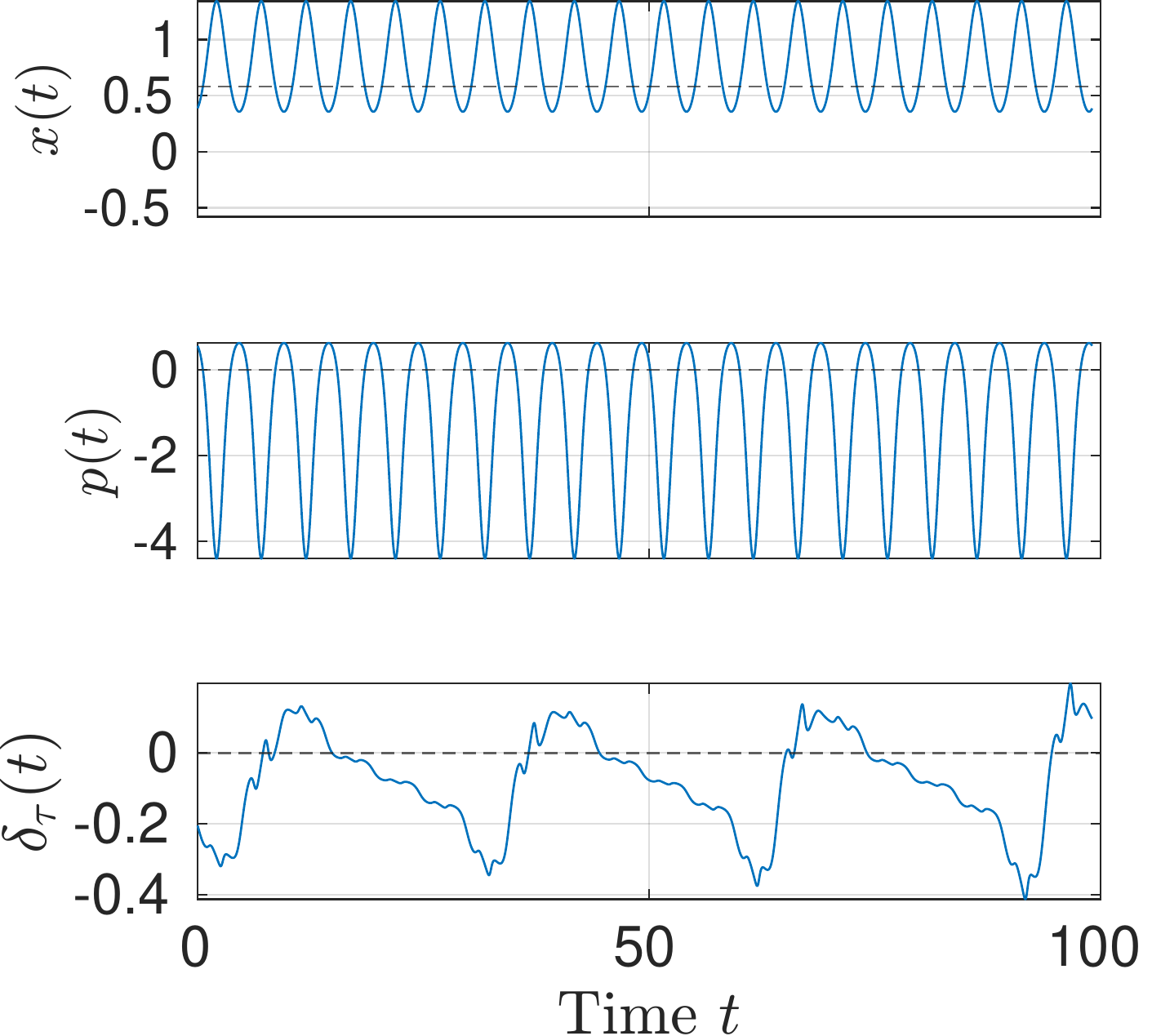}
        \par\smallskip (a)
    \end{minipage}\hfill
    \begin{minipage}[t]{0.32\textwidth}
        \centering
        \includegraphics[width=\linewidth]{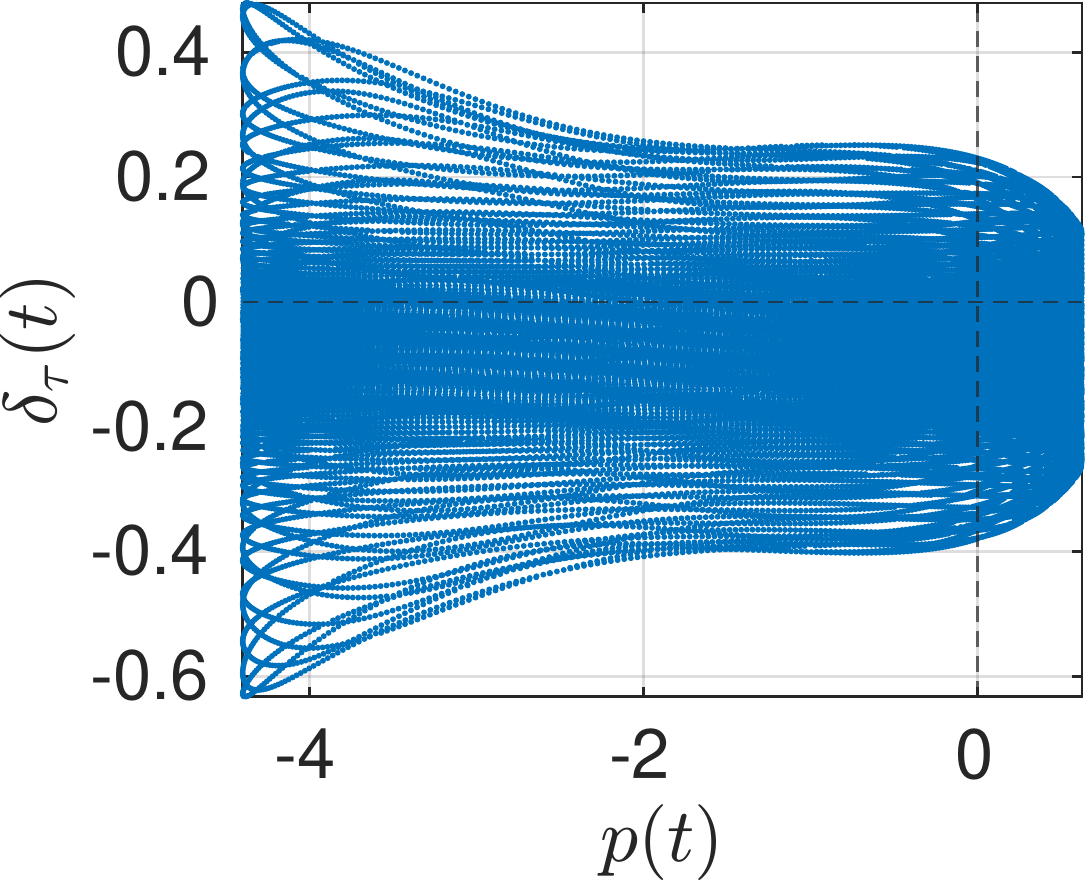}
        \par\smallskip (b)
    \end{minipage}\hfill
    \begin{minipage}[t]{0.32\textwidth}
        \centering
        \includegraphics[width=\linewidth]{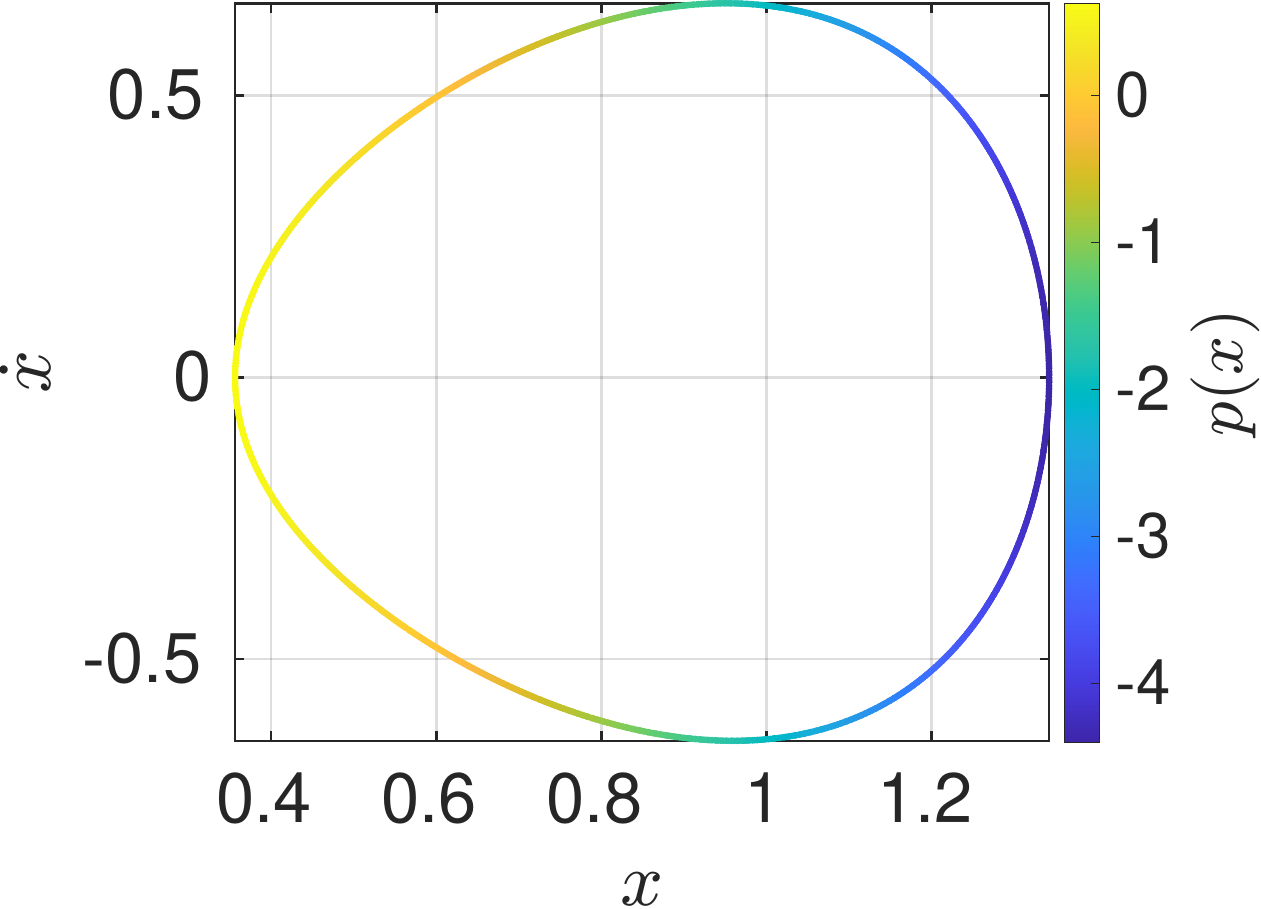}
        \par\smallskip (c)
    \end{minipage}
    \caption{Periodic single-well response at $F=0.2195$, $\omega=1.2687$ ($\lambda_{\max}=-\gamma/2$), shown over $20$ forcing periods after a transient of $400$ periods from $(1,0)$. (a) Time series of the displacement $x(t)$ (dashed line at $x=x_J$), the scalar deviation curvature $p(t)=p(x(t))$ and the windowed KCC growth rate $\delta_\tau(t)$ of Eq.~\eqref{eq:windowed} with $\tau=T_f$. (b) $\delta_\tau$ plotted against $p$ along the orbit. (c) The orbit in the $(x,\dot x)$ plane colored by $p(x)$. The orbit crosses into the Jacobi-unstable band $|x|<x_J$ once per forcing period, yet the asymptotic exponent is negative.}
    \label{fig:periodic_row}
\end{figure}

\begin{figure}[t]
    \centering
    \begin{minipage}[t]{0.32\textwidth}
        \centering
        \includegraphics[width=\linewidth]{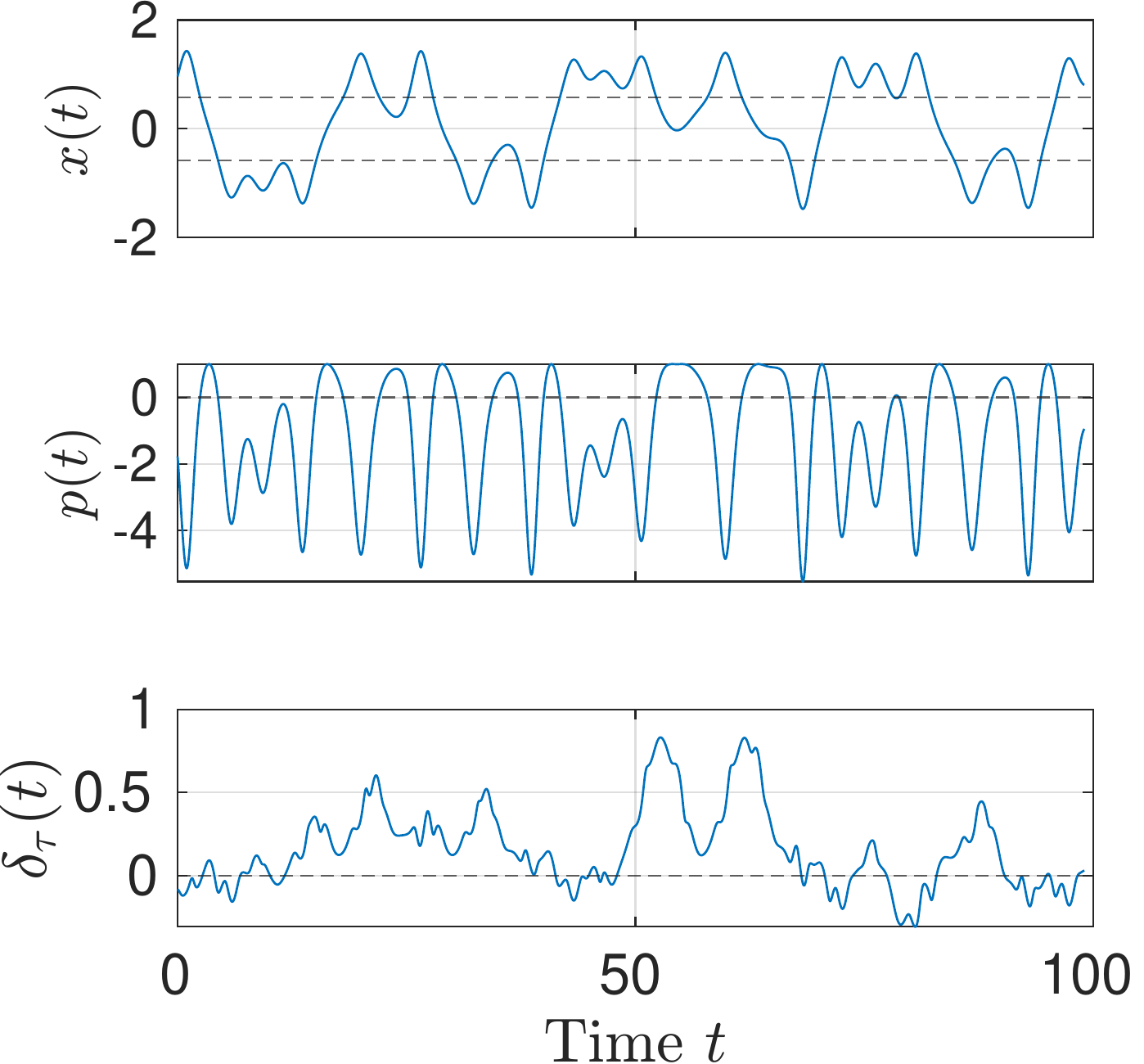}
        \par\smallskip (a)
    \end{minipage}\hfill
    \begin{minipage}[t]{0.32\textwidth}
        \centering
        \includegraphics[width=\linewidth]{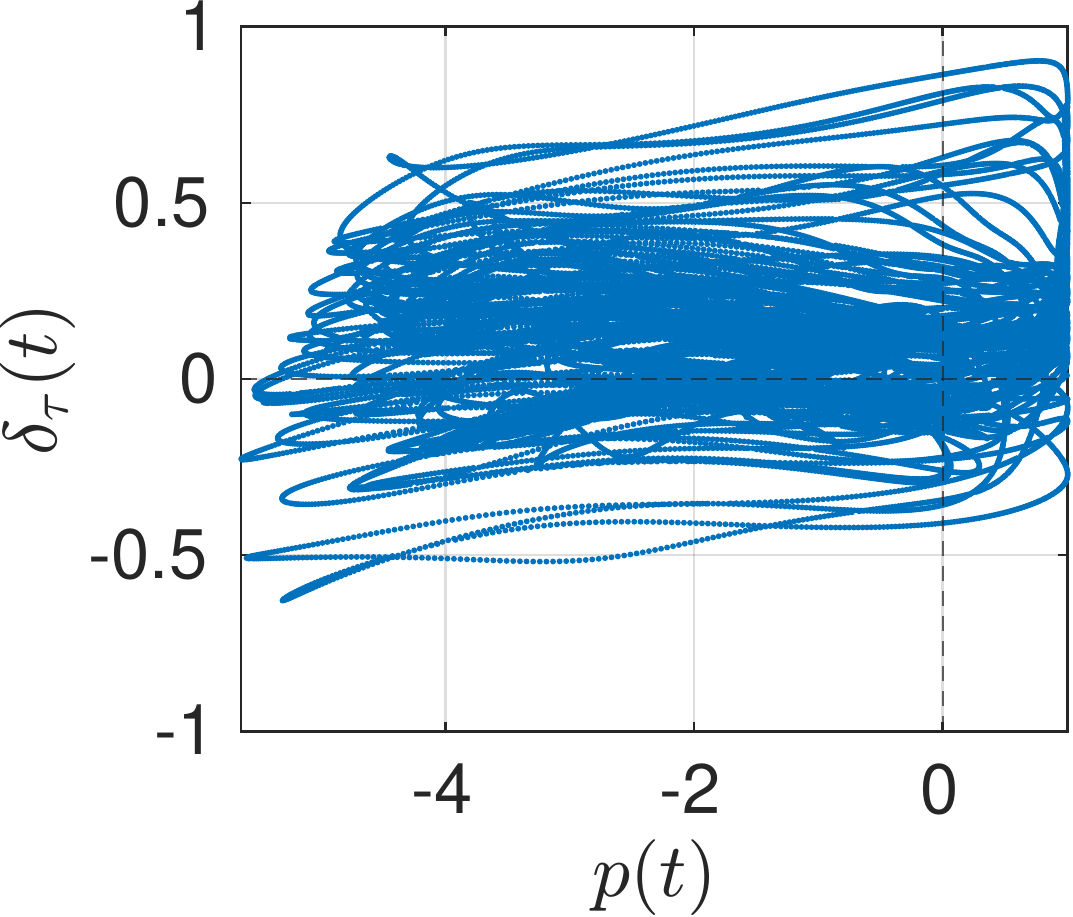}
        \par\smallskip (b)
    \end{minipage}\hfill
    \begin{minipage}[t]{0.32\textwidth}
        \centering
        \includegraphics[width=\linewidth]{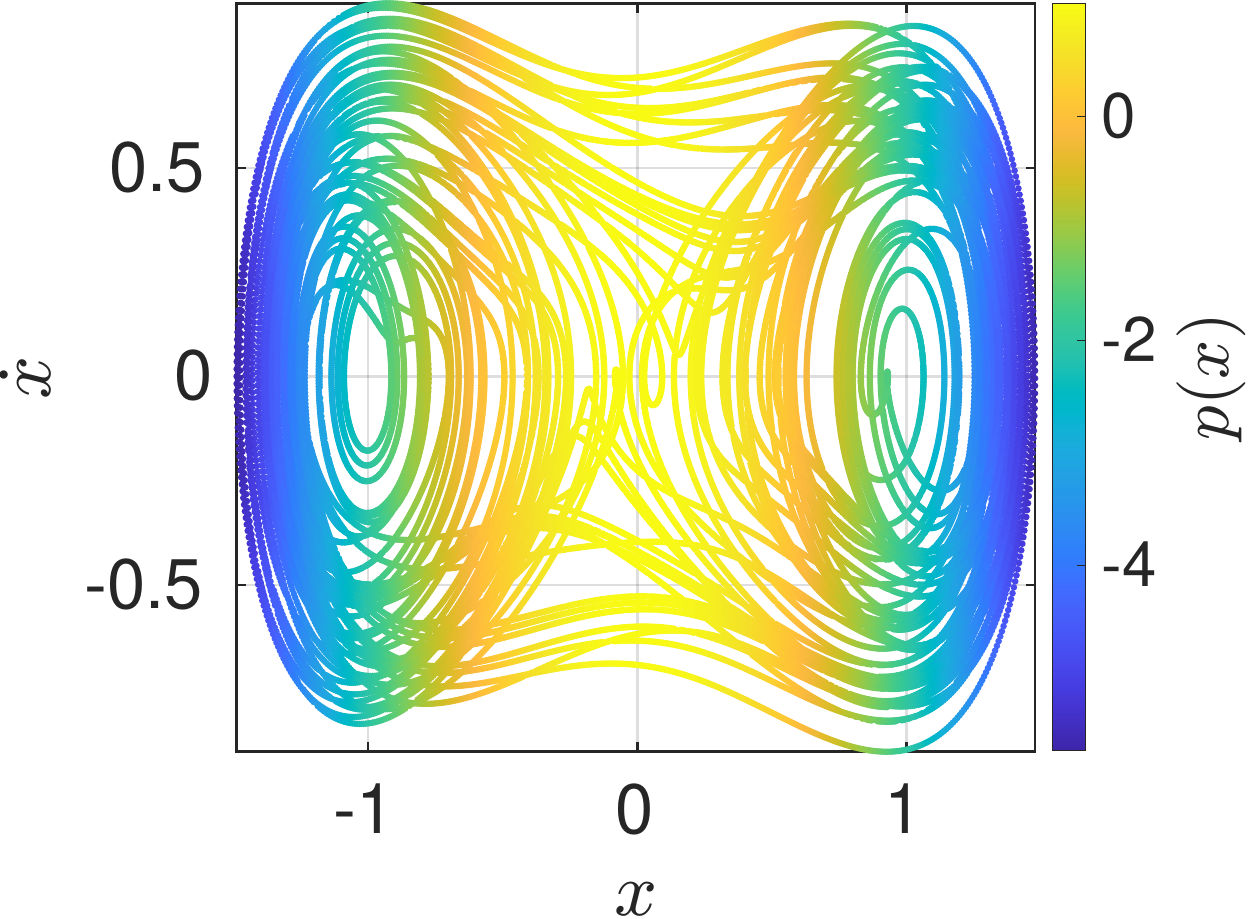}
        \par\smallskip (c)
    \end{minipage}
    \caption{Chaotic response at $F=0.2695$, $\omega=1.2687$, shown in the same format and with the same numerical settings as Fig.~\ref{fig:periodic_row}. (a) Time series of the displacement $x(t)$, the scalar deviation curvature $p(t)$ and the windowed KCC growth rate $\delta_\tau(t)$; dashed lines mark $x=\pm x_J$. (b) $\delta_\tau$ plotted against $p$ along the orbit. (c) The orbit/attractor in the $(x,\dot x)$ plane colored by $p(x)$. The largest bursts of $\delta_\tau$ coincide with prolonged residence near the barrier, where $p(t)$ remains close to its maximum $\alpha+\gamma^2/4$. The scatter in (b) shows that the local growth is not a function of the instantaneous curvature.}
    \label{fig:chaos_row}
\end{figure}

We now test the correspondence of Sec.~\ref{sec:deviation}
numerically and use the constrained KCC deviation to examine how the
instability is built up along the driven trajectory. Throughout,
$\alpha=\beta=1$, $\gamma=0.15$ and $z_0=0$, so that $x_J=0.5790$ and
the floor of Eq.~\eqref{eq:sum} is $-\gamma/2=-0.075$. Except in the
parameter-plane map, $\omega=1.2687$ ($T_f\simeq4.952$). The forcing
amplitude is $F=0.2195$ (periodic response), $F=0.2495$
(initial-condition maps) or $F=0.2695$ (chaotic response), and it is
swept over $0.15\leq F\leq0.40$ in the bifurcation diagram. Unless an
initial-condition grid is used, every trajectory starts from
$(x_0,\dot x_0)=(1,0)$ at $t=0$. The relative and absolute
integration tolerances are $10^{-6}$ and $10^{-8}$ for the grid sweeps
(Figs.~\ref{fig:basins_mle_kcc}, \ref{fig:bifurcation_mle_kcc} and
\ref{fig:parameter_plane_mle_kcc}), $10^{-9}$ and $10^{-11}$ for the
convergence test (Fig.~\ref{fig:convergence_lambda_delta_error}), and
$10^{-10}$ and $10^{-12}$ for the attractor and time-series figures;
transient lengths and averaging intervals are given in the captions.
Both exponents are evaluated along the same reference trajectory with
the same initial direction, $(\xi^1,\xi^2)=(10^{-8},0)$, and the same
norm. The KCC deviation additionally satisfies the tangent
constraint~\eqref{eq:initialconstraint} with $\xi^3(t_0)=0$. Both
deviations are renormalized once per forcing period,
$\Delta t_j=T_f$. After each period the KCC velocity components are
reset to $\dot\xi^1=\xi^2$ and $\dot\xi^2=K(x)\xi^1-\gamma\xi^2$,
which removes numerical drift off the physical subspace, and $\xi$
and $\dot\xi$ are then rescaled by the same factor. If $r_j$ and
$r_j^{(g)}$ denote the amplifications of $v$ and of
$\xi_\perp=(\xi^1,\xi^2)^T$ over the $j$th interval, the two
estimates and their discrepancy are
\begin{equation}
    \widehat{\lambda}_T
    =
    \frac{\displaystyle\sum_j\ln r_j}
         {\displaystyle\sum_j\Delta t_j},
    \qquad
    \widehat{\delta}_T
    =
    \frac{\displaystyle\sum_j\ln r_j^{(g)}}
         {\displaystyle\sum_j\Delta t_j},
    \label{eq:numlambda}
\end{equation}
\begin{equation}
    \varepsilon_T
    =
    \left|
    \widehat{\delta}_T-
    \widehat{\lambda}_T
    \right|.
    \label{eq:error}
\end{equation}
To resolve the instability in time we also use the windowed growth
rate, with window $\tau=T_f$,
\begin{equation}
    \delta_\tau(t)
    =
    \frac{1}{\tau}
    \ln\frac{\|\xi_\perp(t+\tau)\|}{\|\xi_\perp(t)\|},
    \label{eq:windowed}
\end{equation}
whose long-time average is $\delta$. For
Figs.~\ref{fig:periodic_row} and \ref{fig:chaos_row} the deviation is
integrated without renormalization over $100$ periods after a
transient of $400$ periods, sampled at $5\times10^4$ times, and the
first $20$ periods are displayed.

The most direct test of Eq.~\eqref{eq:main} is
Fig.~\ref{fig:convergence_lambda_delta_error}. After a transient of a
few hundred time units, $\widehat{\lambda}_T$ and $\widehat{\delta}_T$
settle to a common value of about $0.135$. The discrepancy
$\varepsilon_T$ stays between $10^{-12}$ and about $2\times10^{-9}$
for $T\leq10^4$ and does not grow systematically, as expected from
the finite-time identity~\eqref{eq:finiteEquality}. The two
computations are numerical integrations of the same linear
initial-value problem and differ only at the level of the
integration error. A residual of order unity, or one growing with
$T$, would signal a violation of the tangent constraint and
contamination by the spurious solutions of
Eq.~\eqref{eq:xi_components}.

Figure~\ref{fig:basins_mle_kcc} compares the two finite-time rates
over a grid of initial conditions. Both maps show the same
interleaved spiral bands around the two wells and the same strongly
contracting bands close to $-\gamma/2$; the color scales differ only
in their mapping. These diagrams are \emph{initial-condition exponent
maps} rather than basins of attraction. They encode a growth rate,
not an attractor, so symmetry-related single-well orbits, related by
$(x,\dot x,z)\mapsto(-x,-\dot x,z+\pi)$, cannot be told apart. They
are also averages over the first $100$ periods with no transient
discarded. At $F=0.2495$, just below the first broad chaotic band,
the asymptotic response from $(1,0)$ is periodic, with an exponent
close to $-0.02$ over $2000$ periods. The positive and near-zero
values in the maps therefore record chaotic transients of varying
duration rather than chaotic attractors, and the intertwined bands
should not by themselves be identified with fractal basin
boundaries.

In the bifurcation diagram, Fig.~\ref{fig:bifurcation_mle_kcc}, both
exponents sit at the floor $-\gamma/2$ for small $F$, where the
response is a single-well periodic orbit with complex Floquet
multipliers. Between $F\simeq0.18$ and $0.25$, isolated spikes
indicate narrow chaotic windows or long chaotic transients. A broad
two-well chaotic band follows at $F\simeq0.26$--$0.30$, with
exponents of about $0.13$--$0.15$. It is interrupted by a periodic
window near $F\simeq0.31$--$0.32$, and chaos returns for most of
$F\gtrsim0.33$, with exponents rising towards $0.2$ at $F=0.4$. All
these features, including the narrow periodic windows inside the
chaotic bands, are resolved identically by the two exponents; the
quoted values of $F$ are readings of the plotted data. In the
$(F,\omega)$ plane, Fig.~\ref{fig:parameter_plane_mle_kcc}, the two
maps again coincide. A broad positive-growth domain occupies
$\omega\gtrsim1$, with its lower tip near $(F,\omega)\simeq(0.28,0.95)$,
crossed by thin regular tongues and bounded below by an inclined
periodic band. At lower frequencies the instability is organized
into narrow inclined bands of alternating sign. The bifurcation
diagram is the cut $\omega=1.2687$ of this plane. Since $K(x)$ and
$p(x)$ depend only on position, changing $\omega$ leaves the
curvature landscape unchanged; it alters only when the trajectory
reaches the central band, how long it stays there and in which well
it lands. The structure of the parameter plane is thus produced
entirely by the timing of the motion against a fixed landscape.

That landscape is shown in Fig.~\ref{fig:attractor_geometry_panels}.
The trajectory winds around the potential minima in the Jacobi-stable
wells, $|x|>x_J$, and crosses the Jacobi-unstable band $|x|<x_J$ as a
bundle of interwell sheets. The partition is strongly asymmetric: $p$
reaches at most $\alpha+\gamma^2/4\simeq1.01$ at the barrier but falls
to about $-5$ in the outer wells, so the unstable band is narrow and
weakly curved. Since $x_J$ differs from the growth threshold $x_K$ by
only $1.6\times10^{-3}$, the sign of $p$ also marks where frozen local
stretching is possible.

The windowed exponent shows how this landscape is used. On the
periodic orbit (Fig.~\ref{fig:periodic_row}), $x(t)$ oscillates
between about $0.35$ and $1.35$ and enters the central band once per
period, yet $\delta_\tau(t)$ is positive only in short episodes and
negative on average: the stretching gained in the band is undone in
the well. Its modulation is slower than the forcing period,
consistent with a slow rotation of the deviation vector when the
Floquet multipliers are complex, so the same $p$ corresponds to a
range of local growth rates. On the chaotic trajectory
(Fig.~\ref{fig:chaos_row}), $\delta_\tau$ is predominantly positive.
The largest bursts, up to about $0.8$ near $t\simeq50$--$65$,
coincide with flat-topped maxima of $p(t)$, when the trajectory
lingers near the barrier top before committing to a well, while
purely intrawell intervals, such as that near $t\simeq80$, give
negative $\delta_\tau$. The scatter in the middle panel shows that
$\delta_\tau$ is not a function of $p$: stretching depends on how
long the trajectory stays in the positively curved region and on the
orientation of the deviation when it enters, both set by the forcing
phase.

This residence effect is quantified on the stroboscopic Poincar\'e
section, $z=0$, in Fig.~\ref{fig:poincare_growth}. To each point we
attach the one-period growth rate $\delta_{T_f}$ of the constrained
KCC deviation, carried along the attractor, whose section average is
$\langle\delta_{T_f}\rangle\simeq0.135=\lambda_{\max}$. We also attach
the fraction $\rho$ of the following period spent in $|x|<x_J$. About
$74\%$ of the points expand. Contraction is concentrated on the lower
arcs of the section, which lie in the wells with $\dot x<0$, and in
small patches at the fold tips. The largest growth, up to
$\delta_{T_f}\simeq0.9$, occurs on the layers with the highest
residence [Fig.~\ref{fig:poincare_growth}(a,b)]. The joint
distribution [Fig.~\ref{fig:poincare_growth}(c)] gives a correlation
$r\simeq0.74$. For $\rho\lesssim0.4$ the conditional mean stays
between about $-0.05$ and $0.1$, and expansion and contraction are
almost equally likely. Beyond this value the mean crosses
$\lambda_{\max}$ and rises nearly linearly to about $0.8$ at
$\rho=1$. Contraction occurs in $26\%$ of all periods but in only
$7\%$ of those with $\rho>0.4$ and $3\%$ of those with $\rho>0.5$.
Periods spent entirely in the wells ($19\%$ of the section) are only
weakly contracting on average ($\langle\delta_{T_f}\rangle\simeq-0.05$),
since the aligned deviation is rotated between the expanding and
contracting directions rather than damped uniformly. The remaining
spread at fixed $\rho$, with a standard deviation of up to about
$0.2$, reflects the orientation of the deviation on entry and the
phase of the barrier crossing. Barrier residence thus accounts for
most of the variability of local stretching. It is a far better
predictor than the instantaneous curvature, and it is the quantity
the forcing controls.

Because the operators $A(t)$ at different times do not commute, the
exponent cannot be obtained by averaging an instantaneous curvature
eigenvalue along the orbit; it is the time-ordered accumulation of
these episodes. Taken together,
Figs.~\ref{fig:basins_mle_kcc}--\ref{fig:chaos_row} show that the KCC
and Lyapunov calculations organize the dynamics identically, as
Eq.~\eqref{eq:main} requires. The added value of the KCC description
is not a new asymptotic criterion for chaos but a geometric
decomposition of the motion into Jacobi-stable and Jacobi-unstable
regions, with a time-resolved account of how the asymptotic growth
is assembled from the passages through them.


\section{Conclusion}
\label{sec:conclusion}

The forced double well Duffing oscillator was analysed using KCC theory. By embedding the system into 3-dimensions $\mathbb{R}^2 \times S^1$, a nonlinear connection is induced. The Berwald connection is trivial. Differentiating the deviation equations gives twice as many free variables, but by imposing the constraint = J on a particular forcing phase, the dynamics are constrained to deviations in the physical directions given by the variation equations at that phase. As such, the finite-time KCC and Lyapunov exponents are equivalent for any averaging time. Asymptotically, $\delta = \lambda_{\max}$ . This was verified numerically with an accuracy of  $2 \times 10^{-9}$, as the value of $ \delta$ was found to be consistent between initial condition plots, bifurcation diagrams and the  $(F,\omega)$ plane. Since $\operatorname{tr}(J) = -\gamma$, the KCC and Lyapunov exponents have a common lower limit of $-\gamma/2$ (achieved in periodic windows). This therefore shows that KCC theory does not give an alternative definition of chaos, but rather a characterization. The scalar curvature $p(x) = -V''(x) + \gamma^2/4$ indicates whether a point exhibits local hyperbolicity or rotation. However, physical stretching can only occur if the curvature is positive, $K(x) > 0$. The curvature tensor in extended phase space verifies this, showing that at turning points, where the eigenvalues of the curvature tensor are the squares of the frozen rates, positive curvature is present. Additional unstable regions depend on velocity and occur outside of the scalar curvature band. Throughout the dynamics, this curvature is unchanged by external driving; however the period of time that each trajectory spends crossing barriers is controlled by driving. Periodic trajectories frequently cross through the Jacobi unstable region without becoming unstable. Chaotic trajectories exhibit significant correlation between the time spent in the unstable region and growth rate ($r \simeq 0.74$). However, even after long times in the unstable region, only $\sim 3\%$ of periods in chaotic trajectories actually exhibit contraction. Therefore, the strange attractor forms due to sequential regular crossing of barriers and uniform damping and non-linear recovery in the wells. A more general method for driving systems independent of second-order representations is still to be developed, as Jacobi decomposition depends on representation. In future work, correlations between time spent in unstable regions and stretching should be investigated in relation to crises. This geometric method should also be extended to other periodically or quasi-periodically driven oscillators and networks of oscillators.\\

\appendix{Calculation of the deviation curvature tensor}
\label{app:deviation_curvature}

The autonomous representation of the forced Duffing oscillator is
\begin{equation}
    \dot{x}=y,\qquad
    \dot{y}=-\gamma y+\alpha x-\beta x^3+F\cos z,
    \qquad
    \dot{z}=\omega.
    \label{eq:app_flow}
\end{equation}
We introduce the base coordinates $X=(x,y,z)^T$, tangent
coordinates $Y^i=\dot X^i$, and
$K(x)=\alpha-3\beta x^2$. Differentiating
Eq.~\eqref{eq:app_flow} gives
\begin{equation}
    \ddot X^1=Y^2,\qquad
    \ddot X^2=K Y^1-\gamma Y^2-F\sin z\,Y^3,
    \qquad
    \ddot X^3=0.
\end{equation}
Writing these equations as $\ddot X^i+2G^i=0$, we obtain
\begin{equation}
    G^1=-\frac{Y^2}{2},\qquad
    G^2=\frac12\left(-K Y^1+\gamma Y^2+F\sin z\,Y^3\right),
    \qquad G^3=0.
    \label{eq:app_G}
\end{equation}
The base and tangent coordinates are treated as independent
when evaluating partial derivatives.

The nonlinear connection follows directly from
$N^i{}_j=\partial G^i/\partial Y^j$:
\begin{equation}
    N=
    \begin{pmatrix}
        0&-\frac12&0\\
        -\frac K2&\frac\gamma2&\frac{F\sin z}{2}\\
        0&0&0
    \end{pmatrix}.
    \label{eq:app_N}
\end{equation}
Since $N$ is independent of $Y$, the Berwald connection
vanishes:
$G^i{}_{jk}=\partial N^i{}_j/\partial Y^k=0$.

Using the convention
$\mathrm D^2\xi^i/\mathrm dt^2=P^i{}_j\xi^j$, with
$\mathrm D\xi^i/\mathrm dt=\dot\xi^i+N^i{}_j\xi^j$,
the deviation curvature tensor is
\begin{equation}
    P^i{}_j=
    -2\frac{\partial G^i}{\partial X^j}
    -2G^\ell G^i{}_{j\ell}
    +Y^\ell\frac{\partial N^i{}_j}{\partial X^\ell}
    +N^i{}_\ell N^\ell{}_j
    +\frac{\partial N^i{}_j}{\partial t}.
    \label{eq:app_P_general}
\end{equation}
The Berwald term vanishes, and the autonomous formulation
has no explicit time dependence. Therefore,
\begin{equation}
    P^i{}_j=
    -2\frac{\partial G^i}{\partial X^j}
    +Y^\ell\frac{\partial N^i{}_j}{\partial X^\ell}
    +N^i{}_\ell N^\ell{}_j.
    \label{eq:app_P_reduced}
\end{equation}
We evaluate these three contributions separately.

Since $\partial K/\partial x=-6\beta x$, the only nonzero
base-coordinate derivatives of $G^i$ are
\begin{equation}
    \frac{\partial G^2}{\partial x}=3\beta xY^1,
    \qquad
    \frac{\partial G^2}{\partial z}
    =\frac{F\cos z}{2}Y^3.
\end{equation}
In particular, $\partial G^2/\partial y=0$ because
$y=X^2$ and $Y^2$ are independent coordinates. Thus,
\begin{equation}
    -2\frac{\partial G}{\partial X}
    =
    \begin{pmatrix}
        0&0&0\\
        -6\beta xY^1&0&-F\cos z\,Y^3\\
        0&0&0
    \end{pmatrix}.
    \label{eq:app_first_term}
\end{equation}
Similarly, the only nonzero coordinate derivatives of
the connection are
\begin{equation}
    \frac{\partial N^2{}_1}{\partial x}=3\beta x,
    \qquad
    \frac{\partial N^2{}_3}{\partial z}
    =\frac{F\cos z}{2}.
\end{equation}
Their contraction with the tangent coordinates gives
\begin{equation}
    Y^\ell\frac{\partial N}{\partial X^\ell}
    =
    \begin{pmatrix}
        0&0&0\\
        3\beta xY^1&0&\frac{F\cos z}{2}Y^3\\
        0&0&0
    \end{pmatrix}.
    \label{eq:app_second_term}
\end{equation}

The final contribution is the matrix product
$(N^2)^i{}_j=\sum_{\ell=1}^{3}N^i{}_\ell N^\ell{}_j$.
Using Eq.~\eqref{eq:app_N}, its nonzero entries are
\begin{align}
    (N^2)^1{}_1
    &=\left(-\frac12\right)\left(-\frac K2\right)
      =\frac K4,
    &
    (N^2)^1{}_2
    &=\left(-\frac12\right)\left(\frac\gamma2\right)
      =-\frac\gamma4,
    \notag\\
    (N^2)^1{}_3
    &=\left(-\frac12\right)\left(\frac{F\sin z}{2}\right)
      =-\frac{F\sin z}{4},
    &
    (N^2)^2{}_1
    &=\left(\frac\gamma2\right)\left(-\frac K2\right)
      =-\frac{\gamma K}{4},
    \notag\\
    (N^2)^2{}_2
    &=\left(-\frac K2\right)\left(-\frac12\right)
      +\left(\frac\gamma2\right)^2
      =\frac{K+\gamma^2}{4},
    &
    (N^2)^2{}_3
    &=\left(\frac\gamma2\right)
      \left(\frac{F\sin z}{2}\right)
      =\frac{\gamma F\sin z}{4}.
    \label{eq:app_products}
\end{align}
Its third row vanishes because $N^3{}_j=0$.

Adding Eqs.~\eqref{eq:app_first_term},
\eqref{eq:app_second_term}, and
\eqref{eq:app_products}, we obtain
\begin{equation}
    P(X,Y)=
    \begin{pmatrix}
        \frac K4&-\frac\gamma4&-\frac{F\sin z}{4}\\
        -3\beta xY^1-\frac{\gamma K}{4}
        &\frac{K+\gamma^2}{4}
        &-\frac{F\cos z}{2}Y^3
         +\frac{\gamma F\sin z}{4}\\
        0&0&0
    \end{pmatrix}.
    \label{eq:app_P_tangent}
\end{equation}
In particular, the derivative contributions to
$P^2{}_1$ combine as
$-6\beta xY^1+3\beta xY^1=-3\beta xY^1$,
while those to $P^2{}_3$ combine as
$-F\cos z\,Y^3+(F\cos z/2)Y^3
=-(F\cos z/2)Y^3$.

Along a physical Duffing trajectory,
$Y^1=y$, $Y^2=-\gamma y+\alpha x-\beta x^3+F\cos z$,
and $Y^3=\omega$. Substituting these relations only
after the partial derivatives have been evaluated gives
\begin{equation}
    P=
    \begin{pmatrix}
        \frac K4&-\frac\gamma4&-\frac{F\sin z}{4}\\
        -3\beta xy-\frac{\gamma K}{4}
        &\frac{K+\gamma^2}{4}
        &-\frac{F\omega\cos z}{2}
         +\frac{\gamma F\sin z}{4}\\
        0&0&0
    \end{pmatrix},
    \qquad K=\alpha-3\beta x^2.
    \label{eq:app_P_final}
\end{equation}
This result also satisfies
$P=\dot J/2+J^2/4$, where $J=Df(X)$ is the flow
Jacobian and the dot denotes differentiation along
the physical trajectory. The zero third row implies
a zero curvature eigenvalue; it does not eliminate the
effect of phase deviations, which enter through the
generally nonzero third-column components.

\appendix{Equivalence of the KCC and Lyapunov Growth Rates}
\label{app:equivalence}

\begin{proposition}
Let $X(t)$ be a physical trajectory of the autonomous Duffing
suspension and let $\xi(t)$ be a KCC deviation satisfying
\begin{equation}
    \dot\xi(t_0)=J(t_0)\xi(t_0),
    \qquad
    \xi^3(t_0)=0.
    \label{eq:appconstraints}
\end{equation}
Let $\xi_\perp=(\xi^1,\xi^2)^T\neq0$, and let $v(t)$ solve the
fixed-phase variational problem
\begin{equation}
    \dot v=A(t)v,
    \qquad
    v(t_0)=\xi_\perp(t_0).
\end{equation}
If the same norm is used for both deviations, then
\begin{equation}
    \delta_T=\lambda_T
\end{equation}
for every $T>0$. If the leading Lyapunov exponent exists and the
initial vector has a nonzero component in the corresponding leading
subspace, then
\begin{equation}
    \boxed{
    \delta
    =
    \lim_{T\rightarrow\infty}\delta_T
    =
    \lambda_{\max}.
    }
\end{equation}
The asymptotic equality is unchanged under any uniformly equivalent
choice of norm.
\end{proposition}

\begingroup
\renewenvironment{proof}{%
  \par\addvspace{12pt plus3pt minus3pt}%
  \noindent{\TEN\it Proof.\quad}\ignorespaces
}{%
  \par\addvspace{12pt plus3pt minus3pt}%
}
\begin{proof}
The second-order representation of the Duffing flow is
\begin{equation}
    \ddot X=J(X)\dot X.
\end{equation}
Linearization about a physical trajectory gives
\begin{equation}
    \ddot\xi
    =
    J(t)\dot\xi+\dot J(t)\xi.
    \label{eq:appsecond}
\end{equation}
Define
\begin{equation}
    r(t)=\dot\xi(t)-J(t)\xi(t).
\end{equation}
Using Eq.~\eqref{eq:appsecond},
\begin{align}
    \dot r
    &=
    \ddot\xi-\dot J\,\xi-J\dot\xi \nonumber\\
    &=
    J\dot\xi+\dot J\,\xi
    -\dot J\,\xi-J\dot\xi
    =0.
\end{align}
Hence $r(t)=r(t_0)$. The first condition in
Eq.~\eqref{eq:appconstraints} gives $r(t_0)=0$, and therefore
\begin{equation}
    \dot\xi(t)=J(t)\xi(t)
\end{equation}
for all subsequent times.

The third component consequently satisfies
$\dot\xi^3=0$. Since $\xi^3(t_0)=0$,
\begin{equation}
    \xi^3(t)=0.
\end{equation}
The remaining components reduce to
\begin{equation}
    \dot\xi_\perp=A(t)\xi_\perp.
\end{equation}
Thus $v$ and $\xi_\perp$ satisfy the same linear initial-value
problem with the same initial vector. Uniqueness gives
\begin{equation}
    \xi_\perp(t)=v(t)
\end{equation}
for every $t\geq t_0$. It follows immediately that
\begin{equation}
    \delta_T
    =
    \frac{1}{T}
    \ln
    \frac{\|\xi_\perp(t_0+T)\|}
         {\|\xi_\perp(t_0)\|}
    =
    \frac{1}{T}
    \ln
    \frac{\|v(t_0+T)\|}
         {\|v(t_0)\|}
    =
    \lambda_T.
\end{equation}

For a Lyapunov-regular trajectory, a generic initial vector having
a nonzero projection onto the leading Lyapunov subspace satisfies
\begin{equation}
    \lim_{T\rightarrow\infty}
    \frac{1}{T}
    \ln
    \frac{\|v(t_0+T)\|}
         {\|v(t_0)\|}
    =
    \lambda_{\max}.
\end{equation}
Combining this result with the finite-time identity gives
\begin{equation}
    \delta=\lambda_{\max}.
\end{equation}

Finally, let $\|\cdot\|_{*,t}$ be uniformly equivalent to the
reference norm, so that constants $0<m\leq M<\infty$, independent
of time, satisfy
\begin{equation}
    m\|w\|
    \leq
    \|w\|_{*,t}
    \leq
    M\|w\|.
\end{equation}
The corresponding finite-time exponent $\delta_{*,T}$ then obeys
\begin{equation}
    \left|
    \delta_{*,T}-\delta_T
    \right|
    \leq
    \frac{1}{T}
    \ln\left(\frac{M}{m}\right).
\end{equation}
The right-hand side vanishes as $T\rightarrow\infty$, proving that
uniformly equivalent norms give the same asymptotic exponent.
\end{proof}
\endgroup

\bibliographystyle{ws-ijbc}
\bibliography{references_kcc_strange}

@article{ott1981strange,
  title={Strange attractors and chaotic motions of dynamical systems},
  author={Ott, Edward},
  journal={Reviews of Modern Physics},
  volume={53},
  number={4},
  pages={655},
  year={1981},
  publisher={APS}
}

@book{ruelle1989chaotic,
  title={Chaotic evolution and strange attractors},
  author={Ruelle, David},
  volume={1},
  year={1989},
  publisher={Cambridge University Press}
}

@article{gilmore1998topological,
  title={Topological analysis of chaotic dynamical systems},
  author={Gilmore, Robert},
  journal={Reviews of Modern Physics},
  volume={70},
  number={4},
  pages={1455},
  year={1998},
  publisher={APS}
}

@article{tsankov2003strange,
  title={Strange attractors are classified by bounding tori},
  author={Tsankov, Tsvetelin D and Gilmore, Robert},
  journal={Physical Review Letters},
  volume={91},
  number={13},
  pages={134104},
  year={2003},
  publisher={APS}
}

@article{tsankov2004topological,
  title={Topological aspects of the structure of chaotic attractors in R 3},
  author={Tsankov, Tsvetelin D and Gilmore, Robert},
  journal={Physical Review E—Statistical, Nonlinear, and Soft Matter Physics},
  volume={69},
  number={5},
  pages={056206},
  year={2004},
  publisher={APS}
}

@article{pikovsky1991symmetry,
  title={Symmetry breaking bifurcation for coupled chaotic attractors},
  author={Pikovsky, Arkady S and Grassberger, Peter},
  journal={Journal of Physics A: Mathematical and General},
  volume={24},
  number={19},
  pages={4587--4597},
  year={1991}
}

@article{Boehmer_2012,
  title={Jacobi stability analysis of dynamical systems -- applications in gravitation and cosmology},
  author={B{\"o}hmer, Christian G. and Harko, Tiberiu and Sabau, Sorin V.},
  journal={Advances in Theoretical and Mathematical Physics},
  volume={16},
  number={4},
  pages={1145--1196},
  year={2012},
  note={arXiv:1010.5464}
}

@article{Harko_2015,
  title={{Kosambi--Cartan--Chern (KCC)} theory for higher-order dynamical systems},
  author={Harko, Tiberiu and Pantaragphong, Praiboon and Sabau, Sorin V.},
  journal={International Journal of Geometric Methods in Modern Physics},
  volume={13},
  pages={1650014},
  year={2016},
  doi={10.1142/S0219887816500146},
  note={arXiv:1509.07940}
}

@article{ueda1991survey,
  title={Survey of regular and chaotic phenomena in the forced Duffing oscillator},
  author={Ueda, Yoshisuke},
  journal={Chaos, Solitons $\&$ Fractals},
  volume={1},
  number={3},
  pages={199--231},
  year={1991},
  publisher={Elsevier}
}

@book{sparrow2012lorenz,
  title={The Lorenz equations: bifurcations, chaos, and strange attractors},
  author={Sparrow, Colin},
  year={2012},
  publisher={Springer Science \& Business Media}
}

@article{letellier2006rossler,
  title={Rossler attractor},
  author={Letellier, Christophe and Rossler, Otto E},
  journal={Scholarpedia},
  volume={1},
  number={10},
  pages={1721},
  year={2006}
}

@article{heagy1994birth,
  title={The birth of strange nonchaotic attractors},
  author={Heagy, JF and Hammel, SM},
  journal={Physica D: Nonlinear Phenomena},
  volume={70},
  number={1-2},
  pages={140--153},
  year={1994},
  publisher={Elsevier}
}

@article{foong2003chaos,
  title={Chaos caused by fatigue crack growth},
  author={Foong, Chee-Hoe and Pavlovskaia, Ekaterina and Wiercigroch, Marian and Deans, William F},
  journal={Chaos, Solitons $\&$ Fractals},
  volume={16},
  number={5},
  pages={651--659},
  year={2003},
  publisher={Elsevier}
}

@article{halekotte2021transient,
  title={Transient chaos enforces uncertainty in the British power grid},
  author={Halekotte, Lukas and Vanselow, Anna and Feudel, Ulrike},
  journal={Journal of Physics: Complexity},
  volume={2},
  number={3},
  pages={035015},
  year={2021},
  publisher={IOP Publishing}
}

@article{yu2003power,
  title={Power system instability and chaos},
  author={Yu, Yixin and Jia, Hongjie and Li, Peng and Su, Jifeng},
  journal={Electric Power Systems Research},
  volume={65},
  number={3},
  pages={187--195},
  year={2003},
  publisher={Elsevier}
}

@article{kumar2019energy,
  title={Energy harvesting from chaos in base excited double pendulum},
  author={Kumar, Rahul and Gupta, Sayan and Ali, Shaikh Faruque},
  journal={Mechanical Systems and Signal Processing},
  volume={124},
  pages={49--64},
  year={2019},
  publisher={Elsevier}
}

@article{boccaletti2002synchronization,
  title={The synchronization of chaotic systems},
  author={Boccaletti, Stefano and Kurths, J{\"u}rgen and Osipov, Grigory and Valladares, DL and Zhou, CS},
  journal={Physics Reports},
  volume={366},
  number={1-2},
  pages={1--101},
  year={2002},
  publisher={Elsevier}
}

@article{wang2010chaotic,
  title={A chaotic image encryption algorithm based on perceptron model},
  author={Wang, Xing-Yuan and Yang, Lei and Liu, Rong and Kadir, Abdurahman},
  journal={Nonlinear Dynamics},
  volume={62},
  number={3},
  pages={615--621},
  year={2010},
  publisher={Springer}
}

@article{amigo2007theory,
  title={Theory and practice of chaotic cryptography},
  author={Amigo, JM and Kocarev, Ljupco and Szczepanski, Janus},
  journal={Physics Letters A},
  volume={366},
  number={3},
  pages={211--216},
  year={2007},
  publisher={Elsevier}
}

@article{liu2023chaotic,
  title={Chaotic vibration control of a composite cantilever beam},
  author={Liu, Xiaopei and Sun, Lin},
  journal={Scientific Reports},
  volume={13},
  number={1},
  pages={17946},
  year={2023},
  publisher={Nature Publishing Group UK, London}
}

@article{holmes1979nonlinear,
  title={A nonlinear oscillator with a strange attractor},
  author={Holmes, Philip},
  journal={Philosophical Transactions for the Royal Society of London. Series A, Mathematical and Physical Sciences},
  pages={419--448},
  year={1979},
  publisher={JSTOR}
}

@article{wiggins1987chaos,
  title={Chaos in the quasiperiodically forced Duffing oscillator},
  author={Wiggins, Stephen},
  journal={Physics Letters A},
  volume={124},
  number={3},
  pages={138--142},
  year={1987},
  publisher={Elsevier}
}

@article{chen2020new,
  title={New insights into a chaotic system with only a Lyapunov stable equilibrium},
  author={Chen, Biyu and Liu, Yongjian and Wei, Zhouchao and Feng, Chunsheng},
  journal={Mathematical Methods in the Applied Sciences},
  volume={43},
  number={15},
  pages={9262--9279},
  year={2020},
  publisher={Wiley Online Library}
}

@article{gupta2016jacobi,
  title={Jacobi stability analysis of Rikitake system},
  author={Gupta, Manish K and Yadav, Chiranjeev K},
  journal={International Journal of Geometric Methods in Modern Physics},
  volume={13},
  number={07},
  pages={1650098},
  year={2016},
  publisher={World Scientific}
}

@article{chen2019jacobi,
  title={The Jacobi stability of a Lorenz-type multistable hyperchaotic system with a curve of equilibria},
  author={Chen, Yuming and Yin, Zongbin},
  journal={International Journal of Bifurcation and Chaos},
  volume={29},
  number={05},
  pages={1950062},
  year={2019},
  publisher={World Scientific}
}

@article{yamasaki2017kcc,
  title={KCC analysis of the normal form of typical bifurcations in one-dimensional dynamical systems: Geometrical invariants of saddle-node, transcritical, and pitchfork bifurcations},
  author={Yamasaki, Kazuhito and Yajima, Takahiro},
  journal={International Journal of Bifurcation and Chaos},
  volume={27},
  number={09},
  pages={1750145},
  year={2017},
  publisher={World Scientific}
}

@article{roy2024kosambi,
  title={Kosambi-Cartan-Chern perspective on chaos: Unveiling hidden attractors in nonlinear autonomous systems},
  author={Roy, Somnath and Ray, Anirban and Chowdhury, A Roy},
  journal={Physical Review E},
  volume={109},
  number={4},
  pages={044205},
  year={2024},
  publisher={APS}
}

@article{harko2016kosambi,
  title={Kosambi--Cartan--Chern (KCC) theory for higher-order dynamical systems},
  author={Harko, Tiberiu and Pantaragphong, Praiboon and Sabau, Sorin V},
  journal={International Journal of Geometric Methods in Modern Physics},
  volume={13},
  number={02},
  pages={1650014},
  year={2016},
  publisher={World Scientific}
}

@article{yang2024dynamics,
  title={Dynamics and Jacobi stability of the controlled 3D Hindmarsh-Rose neuron model},
  author={Yang, Qigui and Lu, Xiaoting},
  journal={Discrete and Continuous Dynamical Systems-B},
  volume={29},
  number={5},
  pages={2227--2256},
  year={2024},
  publisher={Discrete and Continuous Dynamical Systems-B}
}

@article{mishra2021stability,
  title={Stability and bifurcation analysis of a prey--predator model},
  author={Mishra, TN and Tiwari, Bankteshwar},
  journal={International Journal of Bifurcation and Chaos},
  volume={31},
  number={04},
  pages={2150059},
  year={2021},
  publisher={World Scientific}
}

@article{yajima2021geometric,
  title={A geometric interpretation of maximal Lyapunov exponent based on deviation curvature},
  author={Yajima, Takahiro and Nakase, Shintaro},
  journal={International Journal of Geometric Methods in Modern Physics},
  volume={18},
  number={06},
  pages={2150092},
  year={2021},
  publisher={World Scientific}
}

@article{yamasaki2027decomposition,
  title={Decomposition of the Lyapunov spectrum by KCC geometry: The nonlinear connection gives the center, the deviation curvature the spread},
  author={Yamasaki, Kazuhito},
  journal={Chaos, Solitons $\&$ Fractals},
  volume={216},
  pages={119597},
  year={2027},
  publisher={Elsevier}
}

\end{document}